\documentclass[twocolumn,prx,longbibliography,nofootinbib,superscriptaddress]{revtex4-2}

\usepackage[cal=cm]{mathalfa}
\usepackage{amsfonts}
\usepackage{amssymb}
\usepackage{amsmath}
\usepackage{amsthm}
\usepackage{bbm}
\usepackage{physics}
\usepackage{xcolor}
\usepackage[colorlinks=true,linkcolor=teal,citecolor=teal,urlcolor=teal]{hyperref}
\usepackage{cleveref}
\usepackage{booktabs}
\usepackage{graphicx}
\usepackage{soul}

\newtheorem{theorem}{Theorem}
\newtheorem{lemma}[theorem]{Lemma}
\newtheorem{corollary}[theorem]{Corollary}

\newtheorem{definition}[theorem]{Definition}

\newtheorem{fact}[theorem]{Fact}

\AddToHook{env/lemma/begin}{\crefalias{theorem}{lemma}}
\AddToHook{env/corollary/begin}{\crefalias{theorem}{corollary}}
\AddToHook{env/proposition/begin}{\crefalias{theorem}{proposition}}
\AddToHook{env/definition/begin}{\crefalias{theorem}{definition}}
\AddToHook{env/remark/begin}{\crefalias{theorem}{remark}}
\AddToHook{env/fact/begin}{\crefalias{theorem}{fact}}
\AddToHook{env/observation/begin}{\crefalias{theorem}{observation}}

\crefname{theorem}{theorem}{theorems}
\Crefname{theorem}{Theorem}{Theorems}
\crefname{lemma}{lemma}{lemmas}
\Crefname{lemma}{Lemma}{Lemmas}
\crefname{corollary}{corollary}{corollaries}
\Crefname{corollary}{Corollary}{Corollaries}
\crefname{proposition}{proposition}{propositions}
\Crefname{proposition}{Proposition}{Propositions}
\crefname{fact}{fact}{facts}
\Crefname{fact}{Fact}{Facts}

\newcommand{\cP}{\mathcal{P}}

\newcommand{\Fix}{\operatorname{Fix}}
\newcommand{\Stab}{\operatorname{Stab}}

\DeclareMathOperator{\wt}{wt}
\newcommand{\qcode}[1]{\left[\!\left[#1\right]\!\right]}

\definecolor{deepgreen}{HTML}{285943}

\newcommand{\ccrevisionink}{\color{red}\hypersetup{linkcolor=red,citecolor=red,urlcolor=red}}

\begin{document}

\title{Extensive robust magic cost of controlled-Clifford gates}

\author{Zhenhuan Liu}
\thanks{\href{mailto:qubithuan@gmail.com}{qubithuan@gmail.com}}
\affiliation{Quantum Research Center, Technology Innovation Institute (TII), Abu Dhabi, United Arab Emirates}

\author{Tobias Haug}
\affiliation{Quantum Research Center, Technology Innovation Institute (TII), Abu Dhabi, United Arab Emirates}

\author{Zhenyu Cai}
\affiliation{Department of Computing, Imperial College London, 180 Queen's Gate, London SW7 2AZ, United Kingdom}

\author{Leandro Aolita}
\affiliation{Quantum Research Center, Technology Innovation Institute (TII), Abu Dhabi, United Arab Emirates}

\author{Ingo Roth}
\affiliation{Quantum Research Center, Technology Innovation Institute (TII), Abu Dhabi, United Arab Emirates}

\begin{abstract}
Magic enables universal quantum computation beyond the efficiently simulable stabilizer regime but is costly to realize fault tolerantly.
Controlled-Clifford gates implement widely used primitives such as Hadamard and SWAP tests, linear-combination-of-unitaries algorithms, and coherent checks in magic-state cultivation.
We show that for a broad class of these gates on $n$ target qubits, both the single-copy $T$-count and the asymptotic $T$-count per copy under joint compilation scale as $\Theta(n)$ at fixed small approximation error.
This class includes controlled-SWAP and coherent transversal Hadamard checks, and this scaling contrasts with the recent result for the Toffoli gate.
The main techniques for proving the lower bounds rely on two robust stabilizer nullities that quantify the magic cost of approximate compilation.
The obtained extensiveness of the $T$-count holds in spite of simple observations that might otherwise hint at lower magic requirements, such as the fact that controlled-Cliffords feature bounded stabilizer-rank amplification and dephasing only on a single qubit (the control qubit) is enough to fully destroy their magic. The latter in turn motivates alternatives that use fewer $T$ gates in specific tasks. 
In stabilizer codes, we show that the magic cost of logical controlled-Clifford gates can be reduced at the expense of greater error propagation.
In quantum certification, we show that a broad class of states with extensive magic can be certified efficiently using at most one trusted $T$ gate per experimental round.
\end{abstract}

\maketitle

\section{Introduction}
\label{sec:introduction}

Nonstabilizer resources, commonly termed magic, are necessary to escape efficient classical simulation within the stabilizer framework and enable universal quantum computation~\cite{AaronsonGottesman2004,BravyiKitaev2005,HowardCampbell2017}.
Fault-tolerant implementations of the $T$ gate, defined by $T=\operatorname{diag}(1,e^{i\pi/4})$, commonly rely on techniques including magic-state distillation, cultivation, and injection, which can incur substantial space--time overhead~\cite{BravyiHaah2012,CampbellTerhalVuillot2017,FowlerDevittJones2013,OGormanCampbell2017,GidneyShuttyJones2024}.
Determining the minimum $T$-count required by important gate families is therefore central to realistic fault-tolerant resource estimates.

An important family is that of controlled-Clifford (C-Clifford) gates.
For an $n$-qubit Clifford operation $C$, the corresponding C-Clifford gate is
\begin{equation}
U_C
=
\ketbra{0}{0}\otimes I
+
\ketbra{1}{1}\otimes C.
\end{equation}
The choices $C=\operatorname{CNOT}$, $\operatorname{CZ}$, and $\operatorname{SWAP}$ give the Toffoli, CCZ, and Fredkin gates, respectively.
Fredkin gates supply the controlled-SWAP primitive used in overlap estimation, measurements of purities and R\'enyi entropies, and multicopy error mitigation~\cite{BuhrmanCleveWatrousDeWolf2001,EkertEtAl2002,LinkeEtAl2018,Huggins2021VirtualDistillation,koczor2021vsp,liu2025vcp}.
When the queried evolution is Clifford, $U_C$ also provides the interference primitive in Hadamard tests and phase estimation~\cite{Kitaev1995,CleveEkertMacchiavelloMosca1998,AbramsLloyd1999,MitaraiFujii2019}. Controlled transversal Hadamard-type operations underlie the verification of the encoded magic states in magic-state cultivation~\cite{GidneyShuttyJones2024}. 
The multiplexed generalizations, in which a control register coherently selects among different Clifford operations, realize Clifford-valued SELECT oracles in linear-combination-of-unitaries algorithms and qubitization~\cite{ChildsWiebe2012,BerryChildsCleveKothariSomma2015,LowChuang2019}. These applications make the $T$-cost of C-Clifford gates an important quantity to minimize, especially when they act on large registers.

\begin{figure}[htbp]
    \centering
    \includegraphics[width=0.97\linewidth]{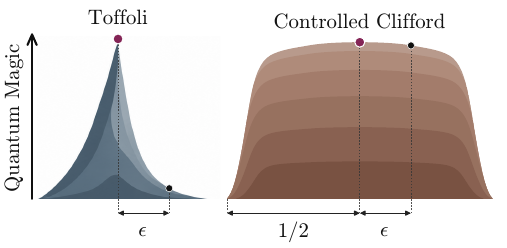}
    \caption{Fragile and robust magic compilation costs.
Multiqubit Toffoli gates and C-Clifford families can both have extensive exact magic costs, as indicated by the comparable peak heights.
Horizontal displacement represents the allowed approximation error $\epsilon$, measured in normalized diamond distance.
The narrow peak illustrates how quickly the Toffoli's magic cost decreases under approximation, whereas the table mountain shows that C-Clifford gates with extensive Pauli displacement retain an extensive magic cost at every fixed $\epsilon<1/2$.}
    \label{fig:overview}
\end{figure}

Their large support, however, contrasts with two indications that their nonstabilizer structure may be simpler than their gate-by-gate decomposition suggests. First, every C-Clifford gate increases stabilizer rank by at most a factor of two, regardless of the target size.
Stabilizer rank is the minimum number of stabilizer states needed to express a pure state as a superposition~\cite{BravyiGosset2016,BravyiEtAl2019}, so the stabilizer representation used for classical simulation grows by at most a constant factor. Magic-state cultivation provides a practical setting in which such C-Clifford gates are efficiently simulated with additional attention to the Clifford error structures~\cite{WanZhongZapirain2026Cultivation,SurtiDaguerreKim2026,chanDiagnosingRestoringDegraded2026}.
Second, completely dephasing the control qubit in the computational basis or discarding it reduces the gate to a stabilizer operation.
The magic of a C-Clifford gate is thus remarkably fragile: regardless of the size of the target register, it relies entirely on the coherence of a single control qubit.

These observations motivate asking whether C-Clifford gates can be compiled with fewer $T$ gates if a small error is allowed. In approximate gate compilation, we require the implemented channel to be within normalized diamond distance $\epsilon$ of the ideal gate, with $\epsilon$ bounding the error even for inputs entangled with a reference.
The multiqubit Toffoli, which shares the same factor-of-two stabilizer-rank bound, illustrates the potential savings. Even though its exact $T$-count is $\Theta(n)$, classical randomization enables an $\epsilon$-approximate trace-preserving implementation using only $\mathcal O(\log(1/\epsilon))$ $T$ gates, independent of $n$~\cite{Beverland2020,GossetKothariZhang2025}.
For C-Clifford gates, the dephased channel described above is at normalized diamond distance $1/2$ from the ideal controlled unitary, so stabilizer operations alone suffice whenever $\epsilon\geq1/2$.
This gives rise to a natural question: \emph{can approximate adaptive compilation similarly reduce the extensive exact $T$-cost of C-Clifford families~\cite{KimLaakkonen2025} at a fixed error $0<\epsilon<1/2$?}

We prove that, unlike the multiqubit Toffoli, C-Clifford gates with extensive Pauli displacement retain $\Theta(n)$ worst-case and average $T$-counts when their full physical channels are approximated at any fixed normalized diamond error $\epsilon<1/2$, as illustrated in Fig.~\ref{fig:overview}.
These families include controlled-SWAP between large registers and the physical controlled-transversal Hadamard-type operations underlying magic-state cultivation.
To prove these lower bounds, we build on Ref.~\cite{GossetKothariZhang2025} and magic resource theory~\cite{leone2022SRE} to introduce two robust stabilizer nullities, one for worst-case cost and one for average cost.
Both quantify how much of the exact-nullity obstruction survives approximation.
A fidelity--nullity tradeoff derived from the infinite-order filtered stabilizer R\'enyi entropy~\cite{TurkeshiDymarskySierant2025} turns these quantities into lower bounds on the corresponding $T$-counts for deterministic adaptive Clifford+$T$ protocols.

For multiplexed Cliffords, a complementary branch-counting argument shows that some gates require $T$-counts exponential in the number of control qubits even at fixed small error.
We further show that jointly compiling many copies of a C-Clifford gate with extensive Pauli displacement still requires $\Theta(n)$ $T$ gates per copy at any fixed per-gate error $\epsilon<1/4$.
Conversely, at most a constant number of high-quality $T$ gates can be recovered per ideal C-Clifford gate on average, so the conversion between the two gates is asymptotically irreversible.

These lower bounds concern the full physical channel, but an application may only require part of its functionality.
We examine two ways this can change the magic cost.
In encoded applications such as magic-state cultivation, the task specifies a logical operation, leaving a choice of physical representatives.
This freedom comes with a trade-off: for a non-Pauli logical Clifford, bounding the spread of errors forces the Pauli displacement, and hence the $T$-count for compiling the full controlled physical channel, to grow at least linearly with the code distance.
A different simplification is possible when the task requires only the control qubit measurement statistics.
For Cliffords satisfying $C^2=e^{i\theta}P$ with $P$ a Pauli, direct measurements on the target state reproduce the outcome distribution of any measurement on the control after the gate, using at most one $T$ gate per sample with no sampling overhead.
As an application, we show that states prepared by unitaries
in the third level of the Clifford hierarchy, including $\ket{T}^{\otimes n}$,
can be certified efficiently using very few $T$ gates.
This demonstrates a huge gap between the magic of the state and the magic required to certify it.

\section{Robust nullity}
\label{sec:magic}

For an $n$-qubit pure state $\ket{\psi}$, let $\Stab(\psi)=\{P\in\cP_n:P\ket{\psi}=\ket{\psi}\}$ denote its Pauli stabilizer group.
The \emph{stabilizer nullity} is defined as~\cite{Beverland2020}
\begin{equation}
\nu(\psi)=n-\log_2|\Stab(\psi)|.
\label{eq:state-nullity}
\end{equation}
A stabilizer state has $\nu=0$, whereas a generic state with no nontrivial Pauli stabilizer has $\nu=n$.
For a unitary $U$, its nullity-generating power is the maximal increase over arbitrary inputs and reference systems, with $I_a$ acting on an $a$-qubit reference:
\begin{equation}
\Delta_\nu(U)
:=
\sup_{a,\ket{\psi}}
\left[
\nu\!\left((U\otimes I_a)\ket{\psi}\right)-\nu(\psi)
\right].
\label{eq:unitary-nullity}
\end{equation}
Throughout this work, the $T$-count is the number of single-qubit $T=\operatorname{diag}(1,e^{i\pi/4})$ gates used, with Clifford gates generated by $H$, $S$, and CNOT available freely.
Let $T_{\rm exact}(U)$ denote the minimum $T$-count of an exact Clifford+$T$ implementation, allowing stabilizer ancillas.
Since Clifford operations preserve nullity and each $T$ gate increases it by at most one~\cite{Beverland2020}, the nullity gives a lower bound on the minimal T-count.

\begin{fact}[Exact magic cost]
\label{fact:exact-cost}
For every unitary $U$, $T_{\rm exact}(U)\geq\Delta_\nu(U)$.
\end{fact}

Stabilizer nullity is intrinsically an exact quantity: an arbitrarily small perturbation can destroy exact Pauli symmetries and change $\nu$ discontinuously.
Consequently, a state with large nullity may be close to one with much smaller nullity, so $\nu$ alone cannot certify approximate synthesis.

In practice, compilation can use more general protocols than fixed unitary circuits. An adaptive protocol can perform intermediate measurements and use their outcomes to decide which operations to apply next. Different measurement records can therefore lead to different sequences of gates and different $T$-counts.
This gives rise to two notions of cost. The worst-case $T$-count is the largest number of $T$ gates used on any branch with nonzero probability, while the average $T$-count is the expected number of $T$ gates over the branches. We therefore seek two finite-error counterparts of exact nullity that lower-bound these respective costs.

For $\nu(\psi)>0$, we define
\begin{equation}
\mu_*(\psi)
:=
\max_{\substack{
P\in\{I,X,Y,Z\}^{\otimes n}\\
|\bra{\psi}P\ket{\psi}|<1
}}
|\bra{\psi}P\ket{\psi}|.
\label{eq:mu-star}
\end{equation}
The restriction removes the exact Pauli stabilizers, whose unit expectation would otherwise obscure the nonstabilizer structure.
Writing $q=\nu(\psi)$, we may choose a Clifford $W$ such that $W\ket{\psi}=\ket{0}^{\otimes(n-q)}\ket{\psi_{\rm c}}$, where $\ket{\psi_{\rm c}}$ has no nontrivial Pauli stabilizers.
The remaining Pauli operators act as logical Paulis on this core, and hence $-2\log_2\mu_*(\psi)$ coincides with the infinite-order filtered stabilizer R\'enyi entropy $\widetilde M_\infty(\psi_{\rm c})$~\cite{TurkeshiDymarskySierant2025}.
Thus $\mu_*(\psi)$ captures the largest residual Pauli bias after all exact stabilizers have been removed and is also related to the magic gap defined in Ref.~\cite{BuGuJaffe2023}.

The connection to approximate synthesis is a fidelity--nullity tradeoff.
If $\nu(\psi)=q>0$ and $\nu(\phi)\leq k$, Appendix~\ref{app:nullity-bound} proves that
\begin{equation}
\abs{\braket{\psi}{\phi}}^2
\leq
\mu_*(\psi)+[1-\mu_*(\psi)]2^{k-q}.
\label{eq:fidelity-nullity}
\end{equation}
Inverting this bound and taking its linear envelope give the two definitions of robust nullities below.
To extend these state-level certificates to unitary compilation, we use a baseline $r$ to account for the nullity of the probe state before the unitary is applied, so that the certificates quantify only the additional nullity required to reach the target output.
For preparation from a stabilizer state, this baseline is simply $r=0$.
\begin{definition}[Worst-case and average robust nullities]
\label{def:robust-nullities}
For a pure state $\ket{\psi}$, an integer baseline $0\leq r<\nu(\psi)$, and $0\leq\epsilon<1-\mu_*(\psi)$, define
\begin{equation}
\begin{aligned}
\nu_{\epsilon;r}^{\rm rob,wc}(\psi)
&:=
\left[
\nu(\psi)-r+
\log_2\!\left(1-\frac{\epsilon}{1-\mu_*(\psi)}\right)
\right]_+,
\\
\nu_{\epsilon;r}^{\rm rob,av}(\psi)
&:=
[\nu(\psi)-r]
\left[
1-\frac{\epsilon}
{[1-\mu_*(\psi)][1-2^{r-\nu(\psi)}]}
\right]_+.
\end{aligned}
\label{eq:state-robust-nullities}
\end{equation}
Here $[x]_+:=\max\{x,0\}$, and both quantities are defined to be zero when $r\geq\nu(\psi)$ or $\epsilon\geq1-\mu_*(\psi)$.
\end{definition}

The two robust nullities admit a natural interpretation through ensemble smoothing.
The ordinary smoothed nullity, $\nu_\epsilon^{\rm sm}(\psi):=\min_{\ket{\phi}:\,|\braket{\psi}{\phi}|^2\geq1-\epsilon}\nu(\phi)$, is the least nullity among pure-state approximations with infidelity at most $\epsilon$~\cite{GuOlivieroLeone2025}.
For an ensemble approximation with average fidelity at least $1-\epsilon$, minimizing either the largest or the average excess nullity over the ensemble
defines $\nu_{\epsilon;r}^{\rm sm,wc}(\psi)$ and $\nu_{\epsilon;r}^{\rm sm,av}(\psi)$, respectively.
The former equals $[\nu_\epsilon^{\rm sm}(\psi)-r]_+$, whereas the latter allows the resource cost to vary across the members of the ensemble.
As proved in Appendix~\ref{app:robust-smoothing}, these ensemble-smoothed quantities are lower-bounded by the corresponding robust nullities,
$\nu_{\epsilon;r}^{\rm sm,x}(\psi)\geq\nu_{\epsilon;r}^{\rm rob,x}(\psi)$ for $x\in\{\mathrm{wc},\mathrm{av}\}$, so the two robust nullities serve as explicit certificates for their respective smoothing notions.
Both certificates recover the exact excess nullity $[\nu(\psi)-r]_+$ at zero error and satisfy $0\leq\nu_{\epsilon;r}^{\rm rob,av}(\psi)\leq\nu_{\epsilon;r}^{\rm rob,wc}(\psi)\leq[\nu(\psi)-r]_+$ at any error $\epsilon$.
Equation~\eqref{eq:state-robust-nullities} also shows how much of this exact value the certificates retain: for fixed $\nu(\psi)-r$, a smaller error suffices to reduce either certificate by a given amount when $\mu_*(\psi)$ is closer to one.

\section{Robust magic cost of approximate compilation}
\label{sec:compilation}

We now use the two state-level certificates to bound the cost of approximating quantum gates.
For a pure probe $\ket{\psi}$ and an arbitrary reference, let $\ket{\psi_U}=(U\otimes I_a)\ket{\psi}$ and take the input nullity as the baseline.
For $x\in\{\mathrm{wc},\mathrm{av}\}$, define
\begin{equation}
\Delta_{\nu,\epsilon}^{\rm rob,x}(U)
:=
\sup_{a,\ket{\psi}}
\nu_{\epsilon;\nu(\psi)}^{\rm rob,x}(\psi_U).
\label{eq:unitary-robust-nullities}
\end{equation}
This construction counts only the nullity that must be generated by the implementation, while allowing the target output to be approximated.
At zero error, both generating powers reduce to $\Delta_\nu(U)$.

To formalize the two compilation costs introduced above, let $\mathfrak A_\epsilon(U)$ be the set of deterministic adaptive Clifford+$T$ protocols $\mathcal A$ whose induced channels satisfy $\tfrac12\|\mathcal E_{\mathcal A}-\mathcal U\|_\diamond\leq\epsilon$, where $\mathcal U(\rho)=U\rho U^\dagger$.
These protocols may use stabilizer ancillas, intermediate Pauli measurements, classical feedforward and randomness, and may discard ancillary systems.
They terminate with probability one and retain all measurement outcomes, so the overall channel is trace preserving and no postselection is allowed.
For each $\mathcal A$, a terminal record $z$ specifies the measurement outcomes and classical random choices in one run.
Let $K_z$ be the number of $T$ gates used on that branch and $p_z(\rho)$ its probability on input $\rho$.

\begin{definition}[Adaptive $T$-counts]
\label{def:adaptive-T-counts}
The worst-case and average $T$-counts are defined as
\begin{equation}
\begin{aligned}
T_\epsilon^{\rm ad,wc}(U)
&:=
\inf_{\mathcal A\in\mathfrak A_\epsilon(U)}
\sup_\rho\sup_{z:\,p_z(\rho)>0}K_z,
\\
T_\epsilon^{\rm ad,av}(U)
&:=
\inf_{\mathcal A\in\mathfrak A_\epsilon(U)}
\sup_\rho\sum_zp_z(\rho)K_z.
\end{aligned}
\label{eq:adaptive-T-counts}
\end{equation}
\end{definition}

\noindent For a fixed input, the two costs differ in how they count gates across branches: the worst-case cost takes the supremum over branches with nonzero probability, while the average cost takes the expectation over them.
Both then take the worst case over inputs before optimizing over admissible protocols~\cite{GossetKothariZhang2025}.
In particular, $T_\epsilon^{\rm ad,av}(U)\leq T_\epsilon^{\rm ad,wc}(U)$.

The ensemble-smoothing interpretation connects the two robust nullities to adaptive compilation.
For a pure input $\ket{\psi}$, a branch using $K_z$ $T$ gates has output nullity at most $\nu(\psi)+K_z$, because stabilizer operations cannot increase nullity on any conditional branch.
When ancillas are discarded, the output still admits a pure-state decomposition obeying this branchwise bound.
A normalized diamond-distance error $\epsilon$ guarantees that the resulting ensemble has average fidelity at least $1-\epsilon$ with the ideal output.
The smoothing relations therefore translate this accuracy requirement into lower bounds on the largest and average branch $T$-counts, respectively.
Optimizing over input probes yields the following theorem, whose detailed proof is given in Appendix~\ref{app:robust-compilation}.

\begin{theorem}[Robust magic cost]
\label{thm:robust-compilation}
For every unitary $U$,
\begin{equation}
\begin{aligned}
T_\epsilon^{\rm ad,wc}(U)
&\geq
\left\lceil\Delta_{\nu,\epsilon}^{\rm rob,wc}(U)\right\rceil,
\\
T_\epsilon^{\rm ad,av}(U)
&\geq
\Delta_{\nu,\epsilon}^{\rm rob,av}(U).
\end{aligned}
\label{eq:robust-compilation}
\end{equation}
\end{theorem}

The multiqubit Toffoli illustrates why extensive exact nullity need not imply a large approximate compilation cost.
For its Clifford-equivalent controlled-phase form $V_n=I-2\ketbra{1^n}{1^n}$, the stabilizer probe $\ket{+}^{\otimes n}$ produces $\ket{\Phi_n}$ with $\nu(\Phi_n)=n$ and $\mu_*(\Phi_n)=1-4/2^n$ for $n\geq3$.
Although its exact nullity grows with $n$, the robustness scale $1-\mu_*(\Phi_n)=2^{2-n}$ shrinks exponentially, making the full-register probe a poor witness at fixed error.
A smaller active register trades some exact nullity for greater robustness: fixing $n-n_0$ qubits to $\ket{1}$ reduces $V_n$ to $V_{n_0}$, whose corresponding probe has nullity $n_0$ and robustness scale $2^{2-n_0}$.
Any compiler for $V_n$ must also approximate its action on these restricted inputs, so the smaller probes still lower-bound the cost of the full gate.
For $3\leq n_0\leq n$ and $\epsilon<2^{2-n_0}$, Theorem~\ref{thm:robust-compilation} gives
\begin{equation}
\begin{aligned}
T_\epsilon^{\rm ad,wc}(V_n)
&\geq
\left\lceil\left[n_0+\log_2(1-\epsilon2^{n_0-2})\right]_+\right\rceil,
\\
T_\epsilon^{\rm ad,av}(V_n)
&\geq
n_0\left[1-\frac{\epsilon2^{n_0-2}}{1-2^{-n_0}}\right]_+.
\end{aligned}
\label{eq:toffoli-bounds}
\end{equation}
For $0<\epsilon\leq1/4$, choosing $n_0=\min\{n,\lfloor\log_2(1/\epsilon)\rfloor+1\}$ ensures $\epsilon2^{n_0-2}\leq1/2$, so both bounds retain a constant fraction of $n_0$.
Both costs are therefore $\Omega(\min\{n,\log(1/\epsilon)\})$, which reproduces the result in Ref.~\cite{GossetKothariZhang2025}.

\section{C-Clifford gates}
\label{sec:controlled}

We now show that C-Clifford gates can support extensive nullity that remains robust at fixed error for both cost conventions.
Let $\overline{\cP}_n:=\cP_n/\{\pm I,\pm iI\}$ be the phase-free Pauli group on the $n$-qubit target.
For a Clifford $C$, define its fixed-Pauli subgroup and \emph{Pauli displacement} by
\begin{equation}
\begin{aligned}
\Fix(C)
&:=
\left\{
P\in\overline{\cP}_n
\;\middle|\;
CPC^\dagger= P
\right\},
\\
\delta(C)
&:=
2n-\log_2|\Fix(C)|.
\end{aligned}
\label{eq:pauli-displacement}
\end{equation}
Thus $\delta(C)$ counts the independent phase-free Pauli directions changed by conjugation with $C$ and can be evaluated from a stabilizer tableau by binary Gaussian elimination.
For $\delta(C)\geq2$, the exact nullity-generating power is $\Delta_\nu(U_C)=\delta(C)+1$, attained by the stabilizer probe $\ket{+}_c\ket{\mathrm{EPR}_n}_{SR}$, where $\ket{\mathrm{EPR}_n}$ consists of $n$ Bell pairs between the target and a reference (a related conclusion is made in Ref.~\cite{JiangWang2023}).
Writing its output as $\ket{\Psi_C}:=(U_C\otimes I_R)\ket{+}_c\ket{\mathrm{EPR}_n}_{SR}$, we further show that $\mu_*(\Psi_C)=1/2$, independently of system size and the relative phase between the control branches; see Appendix~\ref{app:max-entangled}.
Consequently, an extensive displacement yields extensive robust certificates for both costs at every fixed $\epsilon<1/2$.

\begin{theorem}[C-Clifford compilation]
\label{thm:controlled-compilation}
For every Clifford $C$ with $\delta(C)\geq2$ and every $0\leq\epsilon<1/2$,
\begin{equation}
\begin{aligned}
T_{\epsilon}^{\rm ad,wc}(U_C)
&\geq
\left\lceil
\left[
\delta(C)+1+\log_2(1-2\epsilon)
\right]_+
\right\rceil,
\\
T_{\epsilon}^{\rm ad,av}(U_C)
&\geq
[\delta(C)+1]
\left[
1-\frac{2\epsilon}{1-2^{-\delta(C)-1}}
\right]_+.
\end{aligned}
\label{eq:controlled-lower}
\end{equation}
\end{theorem}

At every fixed $\epsilon<1/2$, both lower bounds remain linear in $\delta(C)$: the worst-case bound loses only an additive constant, while the average bound retains an asymptotic fraction $1-2\epsilon$ of the exact nullity-generating power.
Thus, families with $\delta(C)=\Theta(n)$ require $\Omega(n)$ $T$ gates even when approximation, adaptive measurements, and average resource accounting are allowed.
Together with the exact $\mathcal O(n)$-$T$ construction of Ref.~\cite{KimLaakkonen2025}, this establishes $\Theta(n)$ scaling for both costs.
More generally, Appendix~\ref{app:exact_compilation_cost} shows that, under the standard Clifford phase convention, any C-Clifford gate $U_C$ can be implemented exactly using at most $2\delta(C)+3$ $T$ gates.
Our lower bounds are therefore tight up to constant factors whenever $\delta(C)$ grows.

We next consider two practically important C-Clifford primitives: controlled-SWAP, used in overlap estimation and error mitigation, and physical controlled-transversal Hadamard-type operations underlying cultivation checks. Note that for the latter, we consider a compilation task that requires correctness on arbitrary physical target inputs, rather than only on an encoded subspace in the case of cultivation.
For even $n$, let $S_n=\bigotimes_{j=1}^{n/2}\operatorname{SWAP}_{A_jB_j}$ swap two $(n/2)$-qubit registers, so its total number of target qubits is $n$. Write $\mathrm{CSWAP}_n:=U_{S_n}$ and $\mathrm{CH}_n:=U_{H^{\otimes n}}$.
Their Pauli displacements are $\delta(S_n)=n$ and $\delta(H^{\otimes n})=n$, so Theorem~\ref{thm:controlled-compilation} establishes extensive approximate magic costs for both primitives.

\begin{corollary}[Controlled SWAP and transversal Hadamard]
\label{cor:cswap}
For every fixed $0\leq\epsilon<1/2$, $x\in\{\mathrm{wc},\mathrm{av}\}$, and $n\geq2$ (even for $\mathrm{CSWAP}_n$),
\begin{equation}
\begin{aligned}
T_{\epsilon}^{\rm ad,x}(\mathrm{CSWAP}_n)&=\Theta(n),
\\
T_{\epsilon}^{\rm ad,x}(\mathrm{CH}_n)&=\Theta(n).
\end{aligned}
\label{eq:cswap-separation}
\end{equation}
\end{corollary}

The preceding bounds capture linear synthesis costs, but robust nullity can be loose for more complex gates.
Consider a multiplexed Clifford operation $U_{\rm mux}:=\sum_{x\in\{0,1\}^{r_{\rm c}}}\ketbra{x}{x}\otimes C_x$, with $r_{\rm c}$ control qubits and $n$ target qubits.
This family includes Clifford-valued SELECT oracles and quantum multiplexers~\cite{ChildsWiebe2012,LowChuang2019,GirishEtAl2026MagicCommunication}.
As shown in Appendix~\ref{app:limitation_robust_nullity}, both robust nullity-generating powers are at most $r_{\rm c}+2n$, even with arbitrary probes and reference systems.

To go beyond this limitation, we construct a large family of multiplexed Cliffords whose outputs on the same stabilizer probe are well separated, so no single state can accurately approximate two target outputs.
If every gate admitted an implementation with small expected $T$-count, each target would therefore require a distinct accurate output from a low-cost measurement branch.
Circuit counting bounds how many such outputs can be produced with a given $T$ budget, even allowing arbitrary ancillas and Pauli postselection~\cite{LowKliuchnikovSchaeffer2024,GossetKothariWu2026,LiEtAl2026SparseQROM}.
For a sufficiently small budget, these outputs are too few to cover the target family, forcing some multiplexed Cliffords to have large expected $T$-counts and giving the following existence bound.
\begin{theorem}[Multiplexed Clifford compilation]
\label{thm:multiplexed-counting}
There exist universal constants $c_1,c_2>0$ such that, for every $n\geq2$ and $r_{\rm c}\geq1$, some multiplexed Clifford operation on $r_{\rm c}$ control qubits and $n$ target qubits satisfies
\begin{equation}
\begin{aligned}
T_\epsilon^{\rm ad,wc}(U_{\rm mux})
&\geq T_\epsilon^{\rm ad,av}(U_{\rm mux}) \\
&\geq \left[c_1n2^{r_{\rm c}/2}-c_2(n+r_{\rm c})\right]_+ .
\end{aligned}
\label{eq:multiplexed-counting}
\end{equation}
for every $0\leq\epsilon\leq1/64$.
\end{theorem}
The detailed proof is left in Appendix~\ref{app:mux-packing-counting}.
The counting and robust-nullity bounds are complementary.
For sufficiently large $r_{\rm c}$, the counting bound exceeds the $2n+r_{\rm c}$ ceiling of robust nullity, revealing substantially higher synthesis costs.
For small $r_{\rm c}$, however, the subtraction associated with free Clifford operations can offset the leading term, so the estimate need not certify even a cost linear in $n$.
Robust nullity remains valuable in this regime, providing explicit linear lower bounds for the single-control families that the present counting argument does not recover.

\section{Irreversibility of joint C-Clifford compilation}
\label{sec:conversion-rates}

The preceding section showed that compiling a single C-Clifford gate can require $\Theta(n)$ $T$ gates even at fixed approximation error below $1/2$.
Results from quantum compilation and magic-state distillation suggest, however, that the cost per copy can be lower when many copies are compiled jointly.
For example, the quantum mass production theorem shows that compiling many copies of a known unitary $U$ together can require far fewer CNOT gates per copy than compiling a single $U$~\cite{Kretschmer2023}.
A similar result in magic distillation shows that distilling many high-fidelity $T$ states together can require only a constant number of noisy inputs per output, whereas the cost of distilling a single $T$ state grows with the required accuracy~\cite{FangLiu2020,WillsHsiehYamasaki2025}.
This raises a natural question: can compiling many copies of the same C-Clifford gate jointly reduce the $T$-count per copy?

However, for C-Clifford gates with extensive Pauli displacement, the $T$-count per copy remains extensive even under joint approximate compilation.
In the reverse direction, using many ideal C-Clifford gates together yields at most a constant number of high-quality $T$ gates per C-Clifford gate on average.
Conversion between these two magic resources is therefore asymptotically irreversible under stabilizer operations.
Similar irreversibility occurs in mixed-state entanglement manipulation~\cite{LamiRegula2023}, in exact conversions between $T$ and CCZ states~\cite{Beverland2020}, and in approximate conversions between pure qutrit magic states~\cite{RegulaLami2022}.
In our setting, the gap between the $T$-cost of forming a C-Clifford gate and the number of $T$ gates recoverable from it grows with the number of target qubits, even when each output gate is required to be accurate only individually.
This strengthens the lower bound, since a guarantee on the joint diamond error implies the same guarantee for every output copy, but the converse need not hold.
The following theorem summarizes our two results.

\begin{theorem}[Irreversibility of C-Clifford compilation]
\label{thm:conversion-rates}
Let $C$ be an $n$-qubit Clifford with $\delta(C)\geq 2$, and fix an error tolerance $0\leq\epsilon<1/4$.
Consider jointly compiling $m$ copies of the corresponding C-Clifford gate.
For each copy, we require that the actual and ideal channels have normalized diamond distance at most $\epsilon$ after all other outputs are discarded.
Under this per-copy error requirement, the optimal worst-case and average $T$-counts are both $\Theta(m\delta(C))$.

Conversely, for any Clifford $C$, a deterministic adaptive stabilizer protocol using at most $m$ ideal C-Clifford gates, either in the worst case or in expectation, can implement at most $\mathcal O(m)$ $T$ gates at any fixed per-gate normalized diamond error $0\leq\eta<\sin^2(\pi/8)$.
\end{theorem}

The detailed proofs are given in Appendix~\ref{app:conversion-rates}.
To lower-bound the cost of jointly compiling $m$ copies of a C-Clifford gate, we again use stabilizer nullity.
The two robust nullities introduced earlier do not directly apply: for the joint target, they use a single fidelity constraint on the entire output, whereas here the diamond-error guarantee applies to each gate separately.
Instead, we adapt the argument behind the fidelity--nullity bound in Eq.~\eqref{eq:fidelity-nullity} to relate each output block's fidelity to the Pauli stabilizers of the full conditional output state.
The per-gate error bounds then give lower bounds on both the expected and the largest exact nullity across the branches of the adaptive protocol, and hence on the average and worst-case $T$-counts, respectively.
The matching upper bound follows by applying the exact single-copy construction of Appendix~\ref{app:exact_compilation_cost} independently to each copy.

For the reverse direction, dephasing the control after each C-Clifford call turns it into a stabilizer operation. We compare the protocol with this free replacement by counting how many outputs pass a test for the state $\ket{T}:=T\ket{+}$. This count detects accurate individual outputs even when their errors are correlated, and gives the same order of upper bound for an average or a worst-case call budget.
In the exact setting, this bound has a simple explanation based on the recent result that the stabilizer rank of $\ket{T}^{\otimes m_T}$ grows exponentially with the number $m_T$ of output $T$ gates~\cite{LiuZhou2026ExactStabilizerRank}.
As noted above, each C-Clifford can at most double the stabilizer rank, regardless of the number of target qubits, so even a joint protocol can produce at most a constant number of exact $T$ gates per C-Clifford call on average.

\section{Task-dependent magic cost}
\label{sec:task-dependent}

The preceding section shows that broad families of C-Clifford gates require extensive magic even for approximate compilation.
Yet, as noted in the Introduction, discarding the control qubit after the gate, or dephasing it completely in the computational basis, reduces the entire operation to a stabilizer channel.
The need for extensive magic thus hinges on preserving the coherence of a single qubit.
This raises a natural question: can we save magic in tasks that use a C-Clifford gate but do not require its full action on the physical system?
We consider two such settings: encoded tasks such as magic-state cultivation, where different physical gates can implement the same logical operation, and measurement tasks, where only the classical statistics of the control qubit matters.

\subsection{C-Clifford gates in Quantum Error Correction}
C-Clifford gates are used in quantum error correction (QEC) tasks such as magic state cultivation~\cite{GidneyShuttyJones2024}.
These tasks differ from ordinary compilation in an important way: ordinary compilation fixes the physical unitary $C$, whereas an encoded task specifies only its action $\bar C$ on the codespace.
Different physical Cliffords can therefore implement the same logical operation while having different Pauli displacements and, as shown above, different $T$-costs for their controlled versions.
A bare physical $T$ gate is typically much cheaper than a fault-tolerant logical $T$ gate and can even require no additional physical pulse on platforms where diagonal phase gates are implemented by updating the control phase in software.
Nevertheless, reducing the physical $T$-count can still be valuable.
In a concatenated code, a $T$ gate acting on a physical qubit of the outer code is itself a logical $T$ gate on the corresponding inner code block~\cite{JochymOConnorLaflamme2014}.
Physical $T$ gates can also turn a single Pauli fault into a coherent sum of Pauli operators.
Reducing their number may therefore help stabilizer-based simulations that explicitly track fault propagation, although the benefit depends on how the simulator exploits the structure of the logical circuit~\cite{BravyiGosset2016}.

On the other hand, this additional freedom is tensioned against the new constraints placed by the fault tolerance requirement in encoded tasks, or more explicitly, constraints on how fast error can spread. For a physical
Clifford $C$, we can define its \emph{propagated distance} as
\begin{align}
    b(C)&:=\max_{\wt(P)=1}\wt(CPC^\dagger P^\dagger),
\label{eq:single-error-spread}
\end{align}
where $P$ is some single-qubit Pauli error. The propagated distance measures the maximum weight of the difference (i.e. distance)  between the single Pauli error and the corresponding propagated error through $C$.

\begin{theorem}[Code distance, Pauli displacement and error propagation]
\label{thm:distance-displacement}
Let $C$ preserve a $\qcode{n,k_{\rm L},d}$ stabilizer code encoding $k_{\rm L}$ logical qubits and induce a non-Pauli
logical Clifford. Then
\begin{equation}
d\leq b(C)\delta(C).
\label{eq:distance-propagated_distance}
\end{equation}
If $C$ is a tensor product of disjoint Clifford blocks containing at
most $n_{\rm blk}$ qubits each, then $\delta(C)\geq\lceil d/n_{\rm blk}\rceil$.
\end{theorem}

Theorem~\ref{thm:distance-displacement}, proved in Appendix~\ref{app:distance-displacement}, establishes a trade-off between Pauli displacement and error propagation when choosing a physical representative of a non-Pauli logical Clifford.
Different physical Cliffords can implement the same logical gate on the codespace, and their controlled versions can have very different $T$-costs.
The trade-off constrains this freedom: choosing a representative with small displacement $\delta(C)$ forces some single-qubit Pauli error to change on at least $d/\delta(C)$ physical qubits under propagation.
Conversely, if error propagation is to remain bounded as the code distance grows, as required to preserve local stochastic noise~\cite{WebsterVasmerScrubyBartlett2022}, then $\delta(C)=\Omega(d)$.
Theorem~\ref{thm:controlled-compilation} therefore implies that compiling the corresponding physical controlled gate $U_C$ requires $\Omega(d)$ $T$ gates both in the worst case and on average, at every fixed error $\epsilon<1/2$.

This conclusion applies to bounded-spread unitary physical
representatives.  General fault-tolerant gadgets may use
intermediate error correction, measurements, teleportation, or
postselection, and need not implement a single bounded-spread
unitary on the full physical Hilbert space.  The result therefore
does not constitute a lower bound on arbitrary cultivation
protocols.

A simple while typical example is the $\qcode{7,1,3}$ color code used at the beginning of cultivation,
the transversal representative
$C_{\rm tr}=H_{XY}^{\otimes7}$, with $H_{XY}:=(X+Y)/\sqrt2$, has
$\delta(C_{\rm tr})=7$.  Theorem~\ref{thm:controlled-compilation}
therefore gives
\begin{equation}
T_\epsilon^{\rm ad,wc}(U_{C_{\rm tr}})
\geq
\left\lceil
[8+\log_2(1-2\epsilon)]_+
\right\rceil .
\end{equation}
At zero error this gives an eight-$T$ lower bound, compared with
the fourteen-$T$ construction obtained by controlling the seven
single-qubit $H_{XY}$ factors independently.

The logical operation itself admits much cheaper physical
representatives.  Let $\bar X,\bar Y$ be logical Pauli representatives supported on the same three qubits and define
\begin{equation}
C_{\rm P}=\frac{\bar X - \bar Y}{\sqrt2}.
\end{equation}
This Clifford induces the same logical $H_{XY}$ on the codespace
but is Clifford-equivalent to a single-qubit $H_{XY}$, so
$\delta(C_{\rm P})=1$ and its controlled version uses only two
$T$ gates. However, following Eq.~\eqref{eq:distance-propagated_distance}, this comes at the cost of large error propagation distance $b(C_{\rm P})\geq d/\delta(C_{\rm P})=d$, which means a single error in this gate can potentially corrupt the code.

\subsection{Destructive Measurement}
In many quantum information processing tasks, a C-Clifford gate is used only to extract a particular measurement statistic.
If that statistic can be obtained without implementing the full coherent gate, the magic cost can be substantially reduced.
The SWAP test illustrates this possibility: it extracts $\Tr(\rho\sigma)$ through a final $X$ measurement on the control, while discarding the target outputs.
Pairwise Bell measurements and classical parity processing reproduce the same outcome distribution using only stabilizer operations~\cite{GarciaEscartinChamorroPosada2013,CincioEtAl2018}, eliminating the magic cost entirely.

\begin{figure}
\centering
\includegraphics[width=0.99\linewidth]{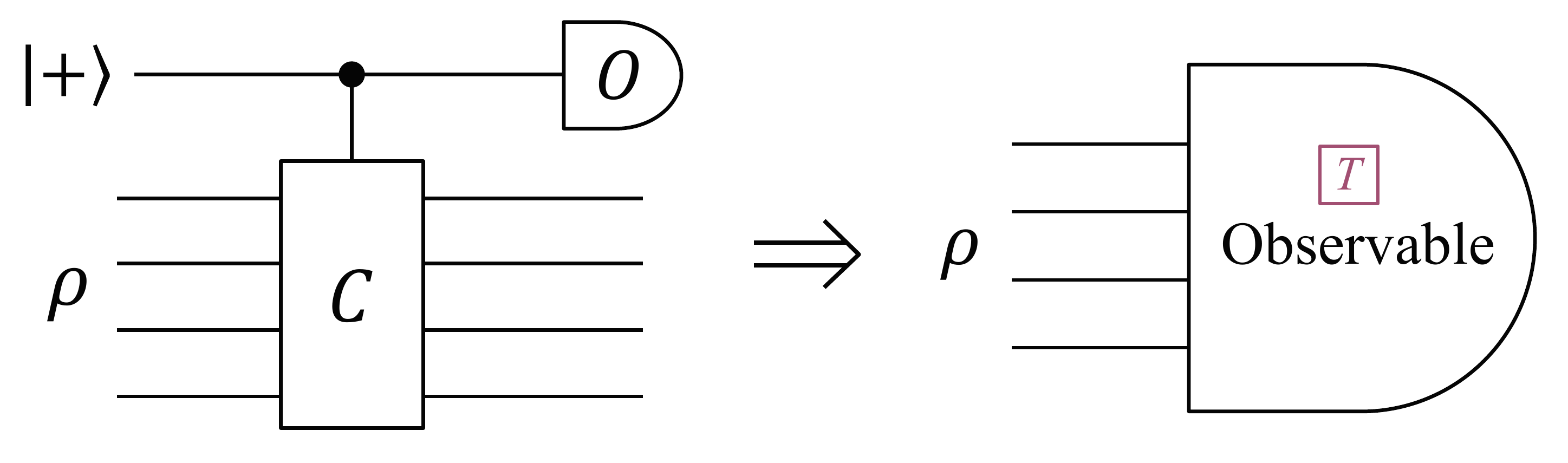}
\caption{
The outcome distribution from a C-Clifford gate and the subsequent control-qubit measurement can be reproduced by a direct measurement of the target register using only at most one $T$ gate. 
}
\label{fig:terminal-replacement}
\end{figure}

Building on the eigenvalue-sampling replacement of Hadamard tests introduced in Ref.~\cite{MitaraiFujii2019}, we identify a general low-magic replacement for the similar setting where the measurement is performed only on the control qubit, as illustrated in Fig.~\ref{fig:terminal-replacement}.
We consider Clifford gates satisfying $C^2=e^{i\theta}P$ for some Pauli $P$, corresponding to the Pauli-square-root Cliffords studied in Ref.~\cite{SurtiDaguerreKim2026}.
This class already contains several extensive-cost families discussed above, including controlled-SWAP and controlled Hadamard gates.
Nevertheless, if $U_C$ is used only to extract information through a final measurement of the control qubit, it can be replaced by a direct measurement of the target register using at most one $T$ gate, with proof provided in Appendix~\ref{app:terminal-replacement}.

\begin{theorem}[Control-measurement replacement]
\label{thm:terminal-replacement}
Let $C$ be an $n$-qubit Clifford satisfying $C^2=e^{i\theta}P$ for a Pauli $P$.
For any target state $\rho$ and any single-qubit observable $O$ measured on the control after $U_C(\ketbra{+}{+}\otimes\rho)U_C^\dagger$, the same outcome distribution can be generated by a target-only protocol using stabilizer operations, classical postprocessing, and at most one $T$ gate per sample.
\end{theorem}

Because the replacement exactly reproduces the outcome distribution of any control-qubit observable $O$, any information obtainable from the final control measurement can instead be extracted from the target register without additional sampling overhead.
The target measurement is generally destructive and need not preserve the conditional target state.
Consequently, if the original circuit applies further operations or measurements to the target after measuring the control, the present protocol cannot in general serve as a direct replacement.

Theorem~\ref{thm:terminal-replacement} has a surprising consequence:
some states with extensive magic, including $\ket{T}^{\otimes n}$, can be verified using a very small number of $T$ gates,
regardless of the system size. 
Thus, a state can contain far more magic
than is needed to verify it.

\begin{corollary}[Verification of third-level states]
\label{cor:third-level-verification}
Let $\ket{\psi}=V\ket{s}$, where $\ket{s}$ is an $n$-qubit stabilizer state
and $V$ belongs to the third level of the Clifford hierarchy.
Then, there is a test using stabilizer operations, no auxiliary qubits, and at most one trusted $T$ gate
that rejects any $n$-qubit input $\rho$ with probability
$(1-\bra{\psi}\rho\ket{\psi})/2$.
In particular, the ideal state always passes.
For $0<\eta,\alpha<1$, testing
$\lceil (2/\eta)\log(1/\alpha)\rceil$ independent copies suffices to reject
an input of infidelity at least $\eta$ with probability at least $1-\alpha$.
Both the number of copies and the total $T$-count are therefore
$\mathcal O(\eta^{-1}\log(1/\alpha))$, independently of $n$.
\end{corollary}

The key observation is that a third-level unitary maps Paulis to Cliffords
under conjugation. To see how this helps with verification, start with
the signed Pauli stabilizer group $\mathcal S$ of $\ket{s}$. Each
$P\in\mathcal S$ stabilizes 
$\ket{s}$, so its conjugate $C_P=VPV^\dagger$
stabilizes
$\ket{\psi}=V\ket{s}$. Measuring $C_P$ therefore gives a check
that the ideal state always passes. The useful point is that $C_P$ is
a Clifford and still satisfies $C_P^2=VP^2V^\dagger=I$. Its sign can be
read out by a Hadamard test: apply $C_P$ conditioned on a control prepared
in $\ket{+}$ and then measure the control in the $X$ basis.
Theorem~\ref{thm:terminal-replacement} replaces this entire circuit
with a destructive measurement on the target register, preserving the
outcome distribution while using at most one trusted $T$ gate.

A fixed check may miss an error, so in each round we sample one $P$
uniformly from $\mathcal S$, measure $C_P$ on $\rho$, and reject on outcome $-1$. The average
check is exactly the target projector:
\begin{equation}
\mathbb E_{P\in\mathcal S}[C_P]
=
V\left(2^{-n}\sum_{P\in\mathcal S}P\right)V^\dagger
=
\ketbra{\psi}{\psi}.
\label{eq:third-level-verification-projector}
\end{equation}
Thus each round rejects with probability $(1-\bra{\psi}\rho\ket{\psi})/2$.
An ideal input always passes, while an input of infidelity at least $\eta$
passes all $M$ independent tests with probability at most $(1-\eta/2)^M$.
The choice of $M$ in the corollary makes this probability at most $\alpha$.
Each round tests the whole register with at most one $T$ gate, so neither
the copy count nor the $T$-count grows with $n$.

\section{Discussion}
\label{sec:discussion}

We show that C-Clifford gates can require extensive $T$-counts even under approximate compilation, despite their fragile magic which can be erased by complete dephasing of a single control qubit.
This cost also persists per gate in the many-copy limit, although only a constant number of high-quality $T$ gates per use can be recovered.
This contrast motivates looking for ways to save magic when a task does not require the full coherent gate.
In a quantum code, different physical Cliffords can implement the same logical operation, and choosing a representative whose controlled version uses fewer $T$ gates can come at the price of greater error propagation.
When only the control measurement outcome is needed, the savings take a different form: for Cliffords satisfying $C^2=e^{i\theta}P$ with $P$ a Pauli, direct measurements on the target reproduce the outcome distribution using at most one $T$ gate per sample, with no sampling overhead.
This motivates new quantum certification protocols that can efficiently certify high-magic state with much fewer magic costs.

We initially expected C-Clifford gates to offer similar savings under approximate compilation as the multiqubit Toffoli, since both increase stabilizer rank by at most a factor of two, regardless of system size.
Indeed, both gates admit a coherent sum of two terms, each of which maps a stabilizer input to an unnormalized stabilizer state.
Our results show where this intuition falls short: counting the terms overlooks how much weight the control gives to the active and inactive sectors.
For an $n$-qubit Toffoli, only one of the $2^{n-1}$ control strings triggers the gate, so the ratio of active to inactive weight on a uniform probe is ${1:(2^{n-1}-1)}$.
For a C-Clifford, the corresponding ratio on our probe remains ${1:1}$ as the target grows.
Randomized compilation can exploit the Toffoli's selective action to achieve a $T$-count independent of $n$ at any fixed nonzero error~\cite{GossetKothariZhang2025}.
For C-Cliffords with extensive Pauli displacement, the two equally weighted branches act differently on extensively many Pauli directions, and no circuit with a sublinear $T$-count can approximate the full gate to any fixed normalized diamond error below $1/2$. 

Our results leave three questions open.
In quantum codes, our analysis is limited to logical C-Clifford gates, for which we find a trade-off between the physical $T$-count and error propagation.
Does this trade-off also apply to other logical magic gates?
A second question is whether the destructive-measurement protocol extends to more general Cliffords, to tasks requiring joint statistics of the control and subsequent target measurements, or to circuits that use the same control qubit at several locations~\cite{liu2025vcp}.
Even replacements that use more than one $T$ gate could offer substantial savings in these settings.
Finally, robust nullity could help identify other gates whose $T$-count drops substantially under approximation, beyond the multiqubit Toffoli and the examples in Ref.~\cite{GossetKothariZhang2025}; randomized or adaptive constructions would then be needed to demonstrate those savings.

\begin{acknowledgments}
We thank Chenyi Zhang, Wang Fang, and David Gosset for helpful discussions. ZC acknowledges support from the EPSRC Quantum Technologies Career Acceleration Fellowship (UKRI1226).
OpenAI's GPT-6.1 contributed substantially to the mathematical derivations in this work.
The authors verified all proofs in detail, including those developed with AI assistance.
The manuscript was written primarily by the authors, with AI assistance.
The authors take full responsibility for the content of the manuscript and the correctness of its results.
\end{acknowledgments}

\bibliography{reference}

\appendix

\section{Robust nullity and deterministic adaptive compilation}
\label{app:robust-nullity}

We first relate fidelity to exact nullity, then establish the smoothing interpretation of the two robust certificates and apply it to deterministic adaptive compilation.

\subsection{Fidelity versus nullity}
\label{app:nullity-bound}

We will use the fact that conditioning on a Pauli-measurement outcome cannot increase nullity.
If the measured Pauli commutes with all input stabilizers, they remain stabilizers of the conditional state.
Otherwise, the commuting subgroup loses one independent generator, which is replaced by the signed measured Pauli.
The number of independent stabilizers therefore cannot decrease on any nonzero-probability branch.

Let $\ket{\psi}$ be an $n$-qubit pure state with $q=\nu(\psi)>0$.
A Clifford $W$ factors out its exact stabilizers as $W\ket{\psi}=\ket{0}^{\otimes(n-q)}\ket{\psi_{\rm c}}$.
In this basis, Paulis anticommuting with a fixed stabilizer have zero expectation, while commuting Paulis restrict to signed Paulis on the core.
The identity restrictions account for the unit-magnitude expectations, so the largest imperfect Pauli expectation is
\begin{equation}
\mu_*(\psi)
=
\max_{Q\in\{I,X,Y,Z\}^{\otimes q}\setminus\{I\}}
\bigl|\bra{\psi_{\rm c}}Q\ket{\psi_{\rm c}}\bigr|
<1.
\label{eq:app-core-bias}
\end{equation}
When $q=0$, all robust certificates vanish and no core parameter is needed.

\begin{lemma}[Fidelity versus nullity]
\label{lem:fidelity-nullity}
For every pure state $\ket{\phi}$ on the same system with $\nu(\phi)\leq k$,
\begin{equation}
\abs{\braket{\psi}{\phi}}^2
\leq
\min\left\{
1,\,
\mu_*(\psi)+[1-\mu_*(\psi)]2^{k-q}
\right\}.
\label{eq:app-fidelity-nullity}
\end{equation}
\end{lemma}

\begin{proof}
For $k\geq q$ the bound is trivial, so assume $k<q$.
Apply $W$ to both states and project the first $n-q$ qubits of $W\ket{\phi}$ onto $\ket{0}^{\otimes(n-q)}$.
If this outcome has zero probability, the overlap vanishes; otherwise, its normalized core $\ket{\phi_{\rm c}}$ has $\nu(\phi_{\rm c})\leq k$ by the Pauli-measurement property above.
Normalization can only increase the squared overlap, so $|\braket{\psi}{\phi}|^2\leq|\braket{\psi_{\rm c}}{\phi_{\rm c}}|^2$.
Write $G=\Stab(\phi_{\rm c})$, with $|G|\geq2^{q-k}$, and let $\Pi_G=|G|^{-1}\sum_{P\in G}P$ project onto its common $+1$ eigenspace.
Since $\ketbra{\phi_{\rm c}}{\phi_{\rm c}}\leq\Pi_G$, Eq.~\eqref{eq:app-core-bias} gives
\begin{equation}
\begin{aligned}
|\braket{\psi_{\rm c}}{\phi_{\rm c}}|^2
&\leq \bra{\psi_{\rm c}}\Pi_G\ket{\psi_{\rm c}}
\\
&\leq \frac{1+(|G|-1)\mu_*(\psi)}{|G|}
\\
&\leq \mu_*(\psi)+[1-\mu_*(\psi)]2^{k-q}.
\end{aligned}
\label{eq:app-stabilizer-projector}
\end{equation}
\end{proof}

\subsection{Smoothing interpretation}
\label{app:robust-smoothing}

Let $\mathfrak E_\epsilon(\psi)$ contain the ensembles $\mathcal Q=\{p_z,\ket{\phi_z}\}_z$ satisfying $\sum_zp_z|\braket{\psi}{\phi_z}|^2\geq1-\epsilon$.
For an integer baseline $r\geq0$, define
\begin{equation}
\begin{aligned}
\nu_{\epsilon;r}^{\rm sm,wc}(\psi)
&:=\inf_{\mathcal Q\in\mathfrak E_\epsilon(\psi)}
\sup_{z:\,p_z>0}[\nu(\phi_z)-r]_+,
\\
\nu_{\epsilon;r}^{\rm sm,av}(\psi)
&:=\inf_{\mathcal Q\in\mathfrak E_\epsilon(\psi)}
\sum_zp_z[\nu(\phi_z)-r]_+.
\end{aligned}
\label{eq:smoothed-nullity-increments}
\end{equation}
These quantities optimize over pure-state decompositions without assigning pure-state nullity to a mixed output.

\begin{lemma}[Robust smoothing bounds]
\label{lem:robust-smoothing}
For every pure state $\ket{\psi}$, integer $r\geq0$, and $0\leq\epsilon\leq1$,
\begin{equation}
\begin{aligned}
\nu_{\epsilon;r}^{\rm sm,wc}(\psi)
&=[\nu_{\epsilon}^{\rm sm}(\psi)-r]_+
\geq\nu_{\epsilon;r}^{\rm rob,wc}(\psi),
\\
\nu_{\epsilon;r}^{\rm sm,av}(\psi)
&\geq\nu_{\epsilon;r}^{\rm rob,av}(\psi).
\end{aligned}
\label{eq:app-robust-smoothing}
\end{equation}
\end{lemma}

\begin{proof}
Every admissible ensemble contains a positive-probability component with fidelity at least $1-\epsilon$, while a pure-state approximation is itself a singleton ensemble.
The optimal worst-case excess nullity therefore equals $[\nu_\epsilon^{\rm sm}(\psi)-r]_+$.
All claims are trivial when $q=\nu(\psi)\leq r$, so assume $q>r$ and write $g=q-r$.

For a pure approximation of fidelity at least $1-\epsilon$, inverting Lemma~\ref{lem:fidelity-nullity} gives
\begin{equation}
[\nu(\phi)-r]_+
\geq
\left[g+\log_2\left(1-\frac{\epsilon}{1-\mu_*(\psi)}\right)\right]_+,
\label{eq:app-worst-inversion}
\end{equation}
whenever $\epsilon<1-\mu_*(\psi)$.
The right-hand side is the worst-case robust certificate; for larger errors it is defined to be zero.
Taking the minimum over pure approximations proves the first inequality.

For the average bound, consider an admissible ensemble and put $x_z=[\nu(\phi_z)-r]_+$ and $b_g=\mu_*(\psi)+[1-\mu_*(\psi)]2^{-g}$.
Since $\nu(\phi_z)\leq r+x_z$, Lemma~\ref{lem:fidelity-nullity} and convexity of the exponential give
\begin{equation}
\begin{aligned}
\abs{\braket{\psi}{\phi_z}}^2
&\leq\min\left\{1,\,
\mu_*(\psi)+[1-\mu_*(\psi)]2^{x_z-g}\right\}
\\
&\leq b_g+(1-b_g)\frac{x_z}{g}.
\end{aligned}
\label{eq:app-linear-envelope}
\end{equation}
For $0\leq x_z\leq g$, the second inequality follows from the convexity of the relevant function, whose graph lies below the line segment joining $(0,b_g)$ and $(g,1)$; for $x_z\geq g$, the right-hand side is at least one.
Averaging this affine bound and using the fidelity constraint yields
\begin{equation}
\sum_zp_zx_z
\geq
g\left[1-\frac{\epsilon}{1-b_g}\right]_+
=\nu_{\epsilon;r}^{\rm rob,av}(\psi).
\label{eq:app-average-inversion}
\end{equation}
The infimum over admissible ensembles proves the average inequality.
\end{proof}

For $q=\nu(\psi)>r$, both robust certificates equal $q-r$ at zero error and vanish for $\epsilon\geq[1-\mu_*(\psi)](1-2^{r-q})$.
Between these endpoints the worst-case expression is concave in $\epsilon$ and therefore lies above the linear average expression.
Together with the zero convention for $q\leq r$, this proves $0\leq\nu_{\epsilon;r}^{\rm rob,av}(\psi)\leq\nu_{\epsilon;r}^{\rm rob,wc}(\psi)\leq[\nu(\psi)-r]_+$.
The baseline enters through $b_g$, the fidelity ceiling at zero excess nullity, which explains why it must be included before forming the average certificate.

\subsection{Adaptive compilation}
\label{app:robust-compilation}

We now show that an adaptive compiler produces an admissible ensemble whose excess nullities are bounded by its branch costs.

\begin{lemma}[Branchwise nullity]
\label{lem:adaptive-nullity}
For a pure input $\ket{\psi}$, any sequence of stabilizer operations and $T$ gates has conditional pure states satisfying
\begin{equation}
\nu(\phi_z)\leq\nu(\psi)+K_z,
\label{eq:branchwise-nullity}
\end{equation}
where $z$ is a nonzero-probability record and $K_z$ counts the $T$ gates executed along that branch.
Ancillas that would be discarded are retained until the end without further interaction.
\end{lemma}

\begin{proof}
Clifford operations and stabilizer ancillas preserve nullity, each $T$ gate increases it by at most one, and conditional Pauli measurements cannot increase it by the argument in Appendix~\ref{app:nullity-bound}.
Applying these facts along each branch proves the claim, irrespective of how later operations depend on earlier outcomes.
Classical random choices are included in $z$.
\end{proof}

\begin{lemma}[Discarding ancillas]
\label{lem:discard}
For any pure state $\ket{\Psi}_{SA}$, the reduced state $\rho_S=\Tr_A\ketbra{\Psi}{\Psi}$ admits a pure-state decomposition whose components have nullity at most $\nu(\Psi)$.
\end{lemma}

\begin{proof}
Measuring $A$ in the computational basis and forgetting the outcome gives exactly the same reduced state as discarding $A$.
Each conditional state is obtained by Pauli-$Z$ measurements, and removing the measured stabilizer factors does not change its nullity.
Thus every component obeys the claimed bound.
\end{proof}

\begin{proof}[Proof of Theorem~\ref{thm:robust-compilation}]
Fix a protocol $\mathcal A\in\mathfrak A_\epsilon(U)$ and a pure probe $\ket{\psi}_{SR}$, and write $\ket{\psi_U}=(U\otimes I_R)\ket{\psi}$ and $r=\nu(\psi)$.
Let $z$ record all measurement outcomes and classical choices, with probability $p_z$ and cost $K_z$.
Lemmas~\ref{lem:adaptive-nullity} and~\ref{lem:discard} give an output decomposition
\begin{equation}
\rho_{\rm out}
=\sum_{z,y}p_zp_{y|z}\ketbra{\phi_{zy}}{\phi_{zy}},
\qquad
\nu(\phi_{zy})\leq r+K_z.
\label{eq:app-output-ensemble}
\end{equation}
The label $y$ only refines the decomposition associated with discarded ancillas and carries no additional $T$ cost and $p_{y|z}$ is the conditional probability of obtaining the computational-basis outcome $y$ on the discarded ancillas, given the original branch label $z$.
The normalized diamond-distance guarantee implies trace distance at most $\epsilon$ from the ideal output on this probe.
Testing the projector $\ketbra{\psi_U}{\psi_U}$ therefore gives
\begin{equation}
\sum_{z,y}p_zp_{y|z}|\braket{\psi_U}{\phi_{zy}}|^2
=\bra{\psi_U}\rho_{\rm out}\ket{\psi_U}
\geq1-\epsilon.
\label{eq:app-diamond-fidelity}
\end{equation}
This is precisely the ensemble constraint in Lemma~\ref{lem:robust-smoothing}.
Since $[\nu(\phi_{zy})-r]_+\leq K_z$, that lemma yields
\begin{equation}
\begin{aligned}
\sup_{z:\,p_z>0}K_z
&\geq\nu_{\epsilon;r}^{\rm sm,wc}(\psi_U)
\geq\nu_{\epsilon;r}^{\rm rob,wc}(\psi_U),
\\
\sum_zp_zK_z
&\geq\nu_{\epsilon;r}^{\rm sm,av}(\psi_U)
\geq\nu_{\epsilon;r}^{\rm rob,av}(\psi_U).
\end{aligned}
\label{eq:app-branch-cost-bounds}
\end{equation}
The record probabilities depend only on the reduced input $\rho_S$, so both left-hand sides are covered by the worst-input costs defined in the main text.
Taking the supremum over probes and references, followed by the infimum over admissible protocols, proves both bounds.

\end{proof}

\section{C-Clifford compilation}

\subsection{Exact compilation}\label{app:exact_compilation_cost}
We first show that the Pauli displacement $\delta(C)$ also gives an upper bound on the $T$-count required to implement the C-Clifford gate $U_C$ exactly.
\begin{lemma}[Exact synthesis from Pauli displacement]
\label{lem:controlled-clifford-displacement-upper}
Let $C$ be an $n$-qubit Clifford specified by a circuit over
$H$, $S$, and $\mathrm{CNOT}$, and let $U_C$ denote its
single-control version. Then $U_C$ has an exact, ancilla-free
Clifford+$T$ implementation using at most $(2\delta(C)+3)$ $T$ gates.
\end{lemma}

\begin{proof}
We use the transvection decomposition of Clifford
operators~\cite{PllahaVolantoTirkkonen2021}, which expresses $C$, up to a Pauli and a phase, as
a product of at most $\delta(C)+1$ Pauli rotations:
\begin{equation}
C=\omega^s P_0 R_{P_1}\cdots R_{P_\ell},
\
R_P:=e^{i\pi P/4},
\
\ell\leq\delta(C)+1,
\label{eq:clifford-displacement-decomposition}
\end{equation}
where the $P_j$ are Hermitian Paulis and $\omega=e^{i\pi/4}$.
The phase is a power of $\omega$ because $C$ is specified by a
standard Clifford circuit.

It suffices to control each factor using the same control qubit.
The key observation is that a controlled $R_P$ splits into two
Pauli rotations of half the angle:
\begin{equation}
U_{R_P}
=
e^{i\pi(I_c\otimes P)/8}\,
e^{-i\pi(Z_c\otimes P)/8}.
\label{eq:controlled-pauli-rotation-split}
\end{equation}
Indeed, the two rotations cancel on the $\ket{0}$ branch and add
on the $\ket{1}$ branch. A Clifford change of basis maps any
nonidentity Pauli to a single-qubit $Z$, so the two factors are
Clifford conjugates of $T^\dagger$ and $T$, respectively, up to
opposite global phases that cancel. Each controlled rotation
therefore costs at most two $T$ gates, regardless of the weight of $P$.

Finally, the controlled Pauli $U_{P_0}$ is Clifford, and the phase
$\omega^s$ contributes only $T^s$ on the control qubit. Since
$T^2=S$ is Clifford, this phase costs at most one additional $T$ gate.
The total $T$-count is thus at most $2\ell+1\leq 2\delta(C)+3$.
\end{proof}

\subsection{Approximate compilation}\label{app:max-entangled}

We derive the approximate compilation bounds by evaluating the nullity and residual Pauli bias of a maximally entangled stabilizer probe.
The following lemma gives both quantities.

\begin{lemma}[Bell-probe resources]
\label{lem:Gamma-resources}
Let $C$ be an $n$-qubit Clifford with $\delta(C)\geq2$.
The Bell probe attains the nullity-generating power of $U_C$.
More precisely, the output
$\ket{\Psi_C}:=(U_C\otimes I_R)\ket{+}_c\ket{\mathrm{EPR}_n}_{SR}$
satisfies
\begin{equation}
\Delta_\nu(U_C)
=
\nu(\Psi_C)
=
\delta(C)+1,
\qquad
\mu_*(\Psi_C)=\frac12.
\label{eq:app-Gamma-resources}
\end{equation}
\end{lemma}

\begin{proof}
We determine the Pauli stabilizers of
\begin{equation}
\begin{aligned}
\ket{\Psi_C}
=&
\frac{\ket0_c\ket{s_0}+\ket1_c\ket{s_1}}{\sqrt2},\\
\ket{s_0}:=&\ket{\mathrm{EPR}_n},
\quad 
\ket{s_1}:=(C\otimes I_R)\ket{\mathrm{EPR}_n}.
\end{aligned}
\end{equation}
Let $Q$ be a Hermitian Pauli on the target and reference registers.
First consider Paulis of the form $I_c\otimes Q$ or $Z_c\otimes Q$.
Their expectations are
\begin{equation}
\begin{aligned}
\bra{\Psi_C}I_c\otimes Q\ket{\Psi_C}
&=
\frac{\bra{s_0}Q\ket{s_0}+\bra{s_1}Q\ket{s_1}}{2},
\\
\bra{\Psi_C}Z_c\otimes Q\ket{\Psi_C}
&=
\frac{\bra{s_0}Q\ket{s_0}-\bra{s_1}Q\ket{s_1}}{2}.
\end{aligned}
\end{equation}
Since both branches are stabilizer states, each branch expectation belongs to $\{0,\pm1\}$.
If $Q$ stabilizes both branches up to sign, exactly one of these two expectations has magnitude one: equal branch eigenvalues select $I_c\otimes Q$, and opposite eigenvalues select $Z_c\otimes Q$.
After adjusting its overall sign, the selected Pauli is an output stabilizer.
If $Q$ does not stabilize both branches up to sign, at least one branch expectation is zero, so both output expectations have magnitude at most $1/2$ and neither Pauli is an output stabilizer.

It therefore remains to count the shared stabilizer directions.
The stabilizer directions of $\ket{s_0}$ are represented by $P\otimes P^T$ for $n$-qubit Paulis $P$.
Such a direction also stabilizes $\ket{s_1}$ up to sign precisely when
$\overline{CPC^\dagger}=\overline P$, or equivalently $\overline P\in\Fix(C)$.
The shared subgroup thus has rank $\dim\Fix(C)=2n-\delta(C)$.
By the correspondence above, the output stabilizers with control factor $I$ or $Z$ have the same rank.

We next show that no Pauli of the form $X_c\otimes Q$ or $Y_c\otimes Q$ can stabilize the output.
These control factors exchange the two branches, so their expectation magnitudes are bounded by
$\abs{\bra{s_0}Q\ket{s_1}}$.
Expanding $\ketbra{s_0}{s_0}$ in its stabilizer group gives
\begin{equation}
\begin{aligned}
\abs{\bra{s_0}Q\ket{s_1}}^2
&=
2^{-2n}
\sum_{G\in\operatorname{Stab}(s_0)}
\bra{s_1}Q^\dagger GQ\ket{s_1}
\\
&\leq
2^{-2n}2^{2n-\delta(C)}
=
2^{-\delta(C)}.
\end{aligned}
\end{equation}
Here $Q^\dagger GQ=\pm G$, so only the
$2^{2n-\delta(C)}$ shared stabilizer directions can contribute, each by at most one.
For $\delta(C)\geq2$, every expectation with control factor $X$ or $Y$ therefore has magnitude at most $1/2$, excluding all such stabilizers.
The output has exactly $2n-\delta(C)$ independent Pauli stabilizers on $2n+1$ qubits, and hence
\begin{equation}
\nu(\Psi_C)
=
(2n+1)-\bigl(2n-\delta(C)\bigr)
=
\delta(C)+1.
\end{equation}

We next bound the nullity increase for an arbitrary input, including one entangled with a reference.
An input Pauli stabilizer that commutes with the gate remains a stabilizer of the output.
More generally, it still provides an output Pauli stabilizer whenever conjugation by the gate maps it to another Pauli.
Since nullity is the number of qubits minus the number of independent Pauli stabilizers, it suffices to bound how many independent stabilizers can be lost.

By definition of $\delta(C)$, there are $2n-\delta(C)$ independent target Paulis satisfying $CPC^\dagger=\pm P$.
If $P$ commutes with $C$, then $I_c\otimes P$ commutes with $U_C$ and is unchanged.
If $P$ anticommutes with $C$, then
\begin{equation}
U_C(I_c\otimes P)U_C^\dagger
=
Z_c\otimes P,
\end{equation}
which is still a Pauli.
The control Pauli $Z_c$ and all reference Paulis are also unchanged.
Thus, with an $a$-qubit reference, we have
$1+2n-\delta(C)+2a$ independent Pauli directions whose products remain Pauli under conjugation.

The full system has $2(n+1+a)$ independent Pauli directions, so membership in this collection imposes only $\delta(C)+1$ binary linear constraints.
If the input has $s$ independent stabilizers, at least $s-\delta(C)-1$ independent products of them satisfy these constraints and survive as output Pauli stabilizers.
The number of independent stabilizers can therefore decrease by at most $\delta(C)+1$, and the nullity can increase by at most the same amount.
The Bell probe has zero input nullity and output nullity $\delta(C)+1$, so it attains this bound:
\begin{equation}
\Delta_\nu(U_C)
=
\nu(\Psi_C)
=
\delta(C)+1.
\end{equation}

Every Pauli expectation with magnitude strictly below one is therefore bounded by $1/2$.
This value is attained by $I_c\otimes Q$ whenever $Q$ stabilizes one branch but its direction does not belong to the other branch group.
Clifford transformations and removal of stabilizer factors preserve the largest Pauli expectation magnitude strictly below one, which equals the largest nonidentity Pauli expectation of the core.
Hence $\mu_*(\Psi_C)=1/2$, completing the proof.
\end{proof}

The Bell input has zero nullity, so its output directly provides certificates for both robust nullity-generating powers.
Substituting Lemma~\ref{lem:Gamma-resources} into Definition~\ref{def:robust-nullities} and applying Theorem~\ref{thm:robust-compilation} gives
\begin{equation}
\begin{aligned}
T_{\epsilon}^{\rm ad,wc}(U_C)
&\geq
\left\lceil
\left[
\delta(C)+1+\log_2(1-2\epsilon)
\right]_+
\right\rceil,
\\
T_{\epsilon}^{\rm ad,av}(U_C)
&\geq
[\delta(C)+1]
\left[
1-\frac{2\epsilon}{1-2^{-\delta(C)-1}}
\right]_+,
\end{aligned}
\label{eq:app-controlled-lower}
\end{equation}
for every $0\leq\epsilon<1/2$, proving Theorem~\ref{thm:controlled-compilation}.

For Corollary~\ref{cor:cswap}, a Pauli direction is fixed by a register SWAP precisely when its labels on each swapped pair coincide.
The $n/2$ swapped pairs contribute two fixed directions each, so the fixed subgroup has dimension $n$ in the $2n$-dimensional target Pauli space. Hence $\delta(S_n)=n$.
A Hadamard fixes the phase-free $Y$ direction and exchanges $X$ and $Z$, giving $\delta(H^{\otimes n})=n$.
Together with the linear-cost implementations described in the main text, these values establish both statements of the corollary.

\section{Counting bounds for multiplexed Clifford compilation}
\label{app:multiplexed-counting}

We first establish a limitation of robust nullity for multiplexed Clifford operations and then prove Theorem~\ref{thm:multiplexed-counting} using circuit counting.
Consider $U_{\rm mux}=\sum_{x\in\{0,1\}^{r_{\rm c}}}\ketbra{x}{x}\otimes C_x$, where each $C_x$ is a Clifford acting on $n$ target qubits.

\subsection{Limitation of robust nullities}
\label{app:limitation_robust_nullity}

We apply the stabilizer-preservation argument from Lemma~\ref{lem:Gamma-resources}.
Since $U_{\rm mux}$ is block diagonal in the control computational basis, it commutes with every control $Z$ operator and acts trivially on any reference.
For an $a$-qubit reference, products of these operators therefore provide $r_{\rm c}+2a$ independent Pauli directions that are unchanged.
The full system has $2(n+r_{\rm c}+a)$ independent Pauli directions, so the same argument shows that at most $2n+r_{\rm c}$ independent input stabilizers can be lost.
Thus, for every pure input $\ket\psi$ and every reference size,
\begin{equation}
\nu\bigl((U_{\rm mux}\otimes I_a)\ket\psi\bigr)
-
\nu(\psi)
\leq 2n+r_{\rm c}.
\label{eq:app-mux-preserved-stabilizers}
\end{equation}

Both robust nullities are bounded by the positive exact nullity gain for the corresponding input.
Optimizing over inputs and references therefore gives
\begin{equation}
\Delta_{\nu,\epsilon}^{\rm rob,x}(U_{\rm mux})
\leq 2n+r_{\rm c},
\qquad
x\in\{\mathrm{wc},\mathrm{av}\}.
\label{eq:app-mux-nullity-ceiling}
\end{equation}
These quantities consequently provide at most linear lower bounds in $n+r_{\rm c}$, even when the actual $T$-count is much larger.

\subsection{Packing and counting for multiplexed Cliffords}
\label{app:mux-packing-counting}

We prove Theorem~\ref{thm:multiplexed-counting} by constructing a large family of multiplexed Cliffords whose outputs on a common stabilizer probe are well separated, and comparing this family with the pure states obtainable from low-cost postselected circuits.
The connection to expected compilation cost is that every accurate implementation with small expected $T$-count must contain a branch that is both inexpensive and close to its target output.

For $n\geq2$, consider the subclass
\begin{equation}
C_x(A)
:=
\prod_{1\leq i<j\leq n}
\operatorname{CZ}_{ij}^{a_{x,ij}},
U_A
:=
\sum_{x\in\{0,1\}^{r_{\rm c}}}
\ketbra{x}{x}\otimes C_x(A),
\end{equation}
where $a_{x,ij}\in\{0,1\}$.
The binary table $A=(a_{x,ij})$ has one row for each control address $x$ and one column for each target pair $(i,j)$.
Each entry independently specifies whether the corresponding $\operatorname{CZ}$ gate is included.
Thus each row specifies one of $2^{\binom n2}$ distinct Clifford operations, and the full table contains
$L:=2^{r_{\rm c}}\binom n2$ binary entries.

Different tables need not give well-separated outputs on a fixed probe, so we first select tables that differ in sufficiently many entries.
Starting from all $2^L$ tables, repeatedly select a remaining table and delete every remaining table within Hamming distance $\lfloor L/4\rfloor$ of it.
Each selection removes at most
\begin{equation}
V_L
:=
\sum_{j=0}^{\lfloor L/4\rfloor}\binom Lj
\leq
3^{L/4}(1+1/3)^L
=
2^{H_2(1/4)L}
\end{equation}
tables, where $H_2(p):=-p\log_2p-(1-p)\log_2(1-p)$.
The inequality follows by using $3^{L/4-j}\geq1$ for $j\leq L/4$ and then applying the binomial theorem.
Since the procedure eventually removes all tables, the selected family $\mathcal F$ satisfies
\begin{equation}
|\mathcal F|
\geq
\frac{2^L}{V_L}
\geq
2^{[1-H_2(1/4)]L}
=
2^{\Omega(2^{r_{\rm c}} n^2)}.
\end{equation}
Any two selected tables have Hamming distance greater than $L/4$.
If they differ on $N_{\rm diff}$ control addresses, their total Hamming distance is at most $N_{\rm diff}\binom n2$, because each address contributes only $\binom n2$ entries.
Consequently, $N_{\rm diff}\geq2^{r_{\rm c}}/4$.

Apply every selected gate to the same stabilizer input and write
$\ket{g_x(A)}:=C_x(A)\ket{+}^{\otimes n}$ for its graph-state output on branch $x$.
The full output is
\begin{equation}
\ket{\Psi_A}
:=
U_A\ket{+}^{\otimes(n+r_{\rm c})}
=
2^{-r_{\rm c}/2}
\sum_x
\ket{x}\otimes\ket{g_x(A)}.
\label{eq:app-mux-packing-states}
\end{equation}
Whenever two rows differ, the corresponding graph states have overlap magnitude at most $1/2$.
Indeed, their overlap is the uniform average of their relative computational-basis phases.
Choose a target pair $(i,j)$ whose $\operatorname{CZ}$ factor differs, and fix all computational-basis bits except those on this pair.
Writing the remaining bits as $u,v$, the relative phase has the form
$(-1)^{uv+\alpha u+\beta v+\gamma}$ for some
$\alpha,\beta,\gamma\in\{0,1\}$.
Its average over these two bits satisfies
\begin{equation}
\left|
\frac14
\sum_{u,v\in\{0,1\}}
(-1)^{uv+\alpha u+\beta v+\gamma}
\right|
=
\frac12.
\end{equation}
Averaging over the other bits cannot increase this magnitude.
The orthogonality of the control addresses makes the full overlap an average of the branch overlaps.
For two selected tables differing on $N_{\rm diff}\geq2^{r_{\rm c}}/4$ addresses, identical branches contribute $1$, while differing branches contribute magnitude at most $1/2$.
Therefore,
\begin{equation}
\begin{aligned}
\abs{\braket{\Psi_A}{\Psi_B}}
&\leq
\frac{2^{r_{\rm c}}-N_{\rm diff}}{2^{r_{\rm c}}}
+
\frac{N_{\rm diff}}{2^{r_{\rm c}}}\cdot\frac12
\\
&\leq
\frac34+\frac14\cdot\frac12
=
\frac78.
\end{aligned}
\label{eq:app-mux-packing-overlap}
\end{equation}
Thus the selected outputs remain separated by a constant independent of $n$ and $r_{\rm c}$.

To compare this packing with low-cost preparations, let $\mathcal R_{n+r_{\rm c},t_0}$ denote the normalized $(n+r_{\rm c})$-qubit pure states, identified up to global phase, obtainable from stabilizer inputs using at most $t_0$ $T$ gates and arbitrary stabilizer operations with postselection, where $t_0$ is a nonnegative integer.
The number of ancillary qubits, Clifford gates, and measurements is unrestricted.
We obtain a count independent of these quantities by describing each fully resolved branch through its stabilizer map.
Consider a branch using $j\leq t_0$ $T$ gates.
Replace these gates by injection of $j$ copies of
$\ket{T}:=(\ket{0}+e^{i\pi/4}\ket{1})/\sqrt2$.
After fixing all classical choices and measurement outcomes, and resolving discarded systems in the computational basis, the remaining process is a stabilizer linear map $\mathcal M$ from $j$ input qubits to $n+r_{\rm c}$ output qubits.
All original stabilizer inputs and ancillary operations are absorbed into $\mathcal M$, and the branch output satisfies
$\ket{\phi}\propto \mathcal M\ket{T}^{\otimes j}$.

For each $j\leq t_0$, the stabilizer map $\mathcal M$ is, up to an overall scalar, uniquely determined by its normalized Choi vector
\begin{equation}
\ket{J_{\mathcal M}}
\propto
\sum_{w\in\{0,1\}^j}
\mathcal M\ket{w}\otimes\ket{w}.
\end{equation}
This vector is a pure stabilizer state on $n+r_{\rm c}+j$ qubits, and it uniquely determines the normalized state proportional to $\mathcal M\ket{T}^{\otimes j}$.
The number of pure stabilizer states on $N$ qubits is
$2^N\prod_{\ell=1}^N(2^\ell+1)$.
Therefore,
\begin{equation}
\begin{aligned}
|\mathcal R_{n+r_{\rm c},t_0}|
&\leq
\sum_{j=0}^{t_0}
2^{n+r_{\rm c}+j}
\prod_{\ell=1}^{n+r_{\rm c}+j}(2^\ell+1)
\\
&\leq
2^{\mathcal O((n+r_{\rm c})^2+t_0^2)}.
\end{aligned}
\label{eq:app-postselected-count}
\end{equation}

We connect this state count to expected compilation cost by fixing $\epsilon_0=1/64$ and $t>0$.
Suppose every $U_A$ with $A\in\mathcal F$ satisfies
$T_{\epsilon_0}^{\rm ad,av}(U_A)<t$.
Choose corresponding deterministic adaptive protocols with normalized diamond error at most $\epsilon_0$ and worst-input expected $T$-count below $t$.
Run each protocol on the common stabilizer probe, condition on all classical records, and refine discarded ancillas into computational-basis outcomes.
This gives
$\rho_A=\sum_zp_z\ketbra{\phi_z}{\phi_z}$,
without changing either the reduced output state or the expected $T$-count.
Let $K_z$ be the $T$-count of the refined branch $z$, suppressing the dependence of the branch data on $A$.
The diamond-error condition bounds the trace distance between $\rho_A$ and the ideal pure output by $\epsilon_0$.
Testing this bound with the projector $\ketbra{\Psi_A}{\Psi_A}$, together with the expected-cost assumption, gives
\begin{equation}
\sum_zp_zK_z<t,
\qquad
\sum_zp_z
\left(1-|\braket{\Psi_A}{\phi_z}|^2\right)
\leq\epsilon_0.
\label{eq:app-mux-branch-averages}
\end{equation}

By Markov's inequality, branches with $K_z\leq2t$ have total probability at least $1/2$.
Their conditional average infidelity is consequently bounded by
\begin{equation}
\frac{
\displaystyle
\sum_{z:K_z\leq2t}
p_z\left(1-|\braket{\Psi_A}{\phi_z}|^2\right)
}{
\displaystyle
\sum_{z:K_z\leq2t}p_z
}
\leq2\epsilon_0.
\end{equation}
At least one of these branches is therefore both inexpensive and accurate.
For each target, select such a branch output $\ket{\phi_A}$, so that
\begin{equation}
\ket{\phi_A}\in
\mathcal R_{n+r_{\rm c},\lfloor2t\rfloor},
\qquad
\abs{\braket{\Psi_A}{\phi_A}}^2
\geq1-2\epsilon_0.
\end{equation}
The selected branch only needs to approximate the target output on this fixed probe; it need not approximate the gate on other inputs.
Postselection is used here solely to identify an output for the counting argument, while the physical compiler remains deterministic and trace preserving.

The overlap bound in Eq.~\eqref{eq:app-mux-packing-overlap} ensures that a single pure state cannot satisfy this fidelity requirement for two different packed targets.
To see this, suppose $\ket{\phi}$ satisfies
$f_A:=\abs{\braket{\Psi_A}{\phi}}^2\geq1-2\epsilon_0$
and
$f_B:=\abs{\braket{\Psi_B}{\phi}}^2\geq1-2\epsilon_0$.
Decomposing both targets into components parallel and orthogonal to $\ket{\phi}$ and applying the Cauchy--Schwarz inequality gives
\begin{equation}
\begin{aligned}
|\braket{\Psi_A}{\Psi_B}|
&\geq
\sqrt{f_Af_B}
-
\sqrt{(1-f_A)(1-f_B)}
\\
&\geq
1-4\epsilon_0
=
\frac{15}{16}
>
\frac78,
\end{aligned}
\end{equation}
a contradiction.
Thus the selected outputs $\ket{\phi_A}$ must be distinct for distinct targets.

If every packed gate admitted the assumed low-cost implementation, there would therefore have to be at least as many low-cost branch outputs as packed targets.
Combining the packing size with Eq.~\eqref{eq:app-postselected-count} yields
\begin{equation}
2^{\Omega(2^{r_{\rm c}} n^2)}
\leq
|\mathcal R_{n+r_{\rm c},\lfloor2t\rfloor}|
\leq
2^{\mathcal O((n+r_{\rm c})^2+t^2)}.
\label{eq:app-mux-counting-comparison}
\end{equation}
Taking logarithms implies
$c_0 n^2 2^{r_{\rm c}}\leq c_3((n+r_{\rm c})^2+t^2)$ for universal constants $c_0,c_3>0$, and hence
$t\geq c_1n2^{r_{\rm c}/2}-c_2(n+r_{\rm c})$ for universal constants $c_1,c_2>0$.
Since this necessary condition holds whenever
$t>\max_{A\in\mathcal F}T_{\epsilon_0}^{\rm ad,av}(U_A)$,
at least one $U_A$ satisfies
\begin{equation}
T_{\epsilon_0}^{\rm ad,av}(U_A)
\geq
c_1n2^{r_{\rm c}/2}-c_2(n+r_{\rm c}).
\end{equation}
Choose this hard unitary at $\epsilon_0$.
Monotonicity in the allowed error gives the same lower bound for this unitary at every $0\leq\epsilon\leq\epsilon_0$.
Finally,
$T_\epsilon^{\rm ad,wc}(U_A)\geq T_\epsilon^{\rm ad,av}(U_A)$
establishes the worst-case bound and completes the proof.

It is also worth noting that, allowing general Clifford branches rather than Pauli branches yields a stronger existential lower bound: Ref.~\cite{LiEtAl2026SparseQROM} proves an $\Omega(\sqrt{n}\,2^{r_{\rm c}/2})$ bound for some dense Pauli-valued QROMs, whereas our Clifford construction gives $\Omega(n2^{r_{\rm c}/2})-\mathcal O(n+r_{\rm c})$, improving the target-size dependence by a factor of $\sqrt n$.

\section{Many-copy formation and distillation}
\label{app:conversion-rates}

We use the same per-gate error criterion in both directions. If a joint channel $\mathcal E$ implements several copies of $\mathcal V$, the error on block $i$ is at most $e$ when
\begin{equation}
\tfrac12\bigl\|
\Tr_{\ne i}^{\rm out}\!\circ\mathcal E
-\mathcal V\circ\Tr_{\ne i}^{\rm in}
\bigr\|_\diamond\leq e .
\label{eq:many-marginal-error}
\end{equation}
Both channels act on the full input, but only output $i$ is retained. Thus the inputs may be entangled with one another or with a reference, and errors on different outputs need not be independent.

\subsection{Compilation from \texorpdfstring{$T$}{T} gates}
\label{app:many-formation}

Use one copy of the stabilizer probe from Lemma~\ref{lem:Gamma-resources} for each of the $m$ gates. For $\delta(C)\geq2$, a Clifford change of basis separates each ideal output into stabilizer factors and a pure core $\ket{\psi}$ on $q=\delta(C)+1$ qubits. Its defining property here is that $\abs{\bra{\psi}P\ket{\psi}}\leq1/2$ for every nonidentity Pauli $P$ on the core. Apply the same change of basis to the actual outputs and discard the same factors. Resolving the measurement records and discarded systems gives pure states $\ket{\phi_z}$ on the $m$ cores with probabilities $p_z$. Since the input was a stabilizer state, the number $K_z$ of $T$ gates used on branch $z$ is at least $\nu(\phi_z)$ by Lemmas~\ref{lem:adaptive-nullity} and~\ref{lem:discard}.

The key point is that a block with fidelity above $3/4$ cannot be touched by any stabilizer of the joint branch. To see this, fix a branch $z$, let $\rho_{z,i}$ be its reduced state on block $i$, and suppose a global stabilizer acts there as a nonidentity Hermitian Pauli $P$. Tracing out the other blocks gives $P\rho_{z,i}P=\rho_{z,i}$. Hence $\rho_{z,i}$ has the same fidelity with $\ket{\psi}$ and with $P\ket{\psi}$. This common fidelity is at most the largest eigenvalue of the average of the two projectors:
\begin{equation}
\begin{aligned}
F_{z,i}:=\bra{\psi}\rho_{z,i}\ket{\psi}
&\leq\left\|\frac{\ketbra{\psi}{\psi}
                   +P\ketbra{\psi}{\psi}P}{2}\right\|_\infty \\
&=\frac{1+\abs{\bra{\psi}P\ket{\psi}}}{2}
\leq\frac34 .
\end{aligned}
\label{eq:many-formation-orbit}
\end{equation}
The equality follows by diagonalizing the two-projector sum on the span of the two vectors.

Let $B_z$ be the set of blocks touched by at least one stabilizer on branch $z$. All branch stabilizers are supported on the $q|B_z|$ qubits in these blocks. A commuting Pauli group on that many qubits has at most $q|B_z|$ independent stabilizers, so $\nu(\phi_z)\geq q(m-|B_z|)$. It remains to count the touched blocks on average. On each block $i$, testing the actual output against the ideal core gives $\sum_z p_z(1-F_{z,i})\leq\epsilon$ by Eq.~\eqref{eq:many-marginal-error}. Whenever $i\in B_z$, the infidelity is at least $1/4$ by Eq.~\eqref{eq:many-formation-orbit}. Thus $\Pr_z(i\in B_z)\leq4\epsilon$. Summing these probabilities over the $m$ blocks yields
\begin{equation}
\sum_z p_z K_z
\geq q\bigl(m-\mathbb E_z|B_z|\bigr)
\geq (1-4\epsilon)m\bigl(\delta(C)+1\bigr).
\label{eq:many-formation-branch}
\end{equation}
This is the expected cost on one fixed input, so it lower-bounds both cost conventions. Conversely, separate exact implementations use at most $m(2\delta(C)+3)$ $T$ gates by Lemma~\ref{lem:controlled-clifford-displacement-upper}.

\subsection{Distilling \texorpdfstring{$T$}{T} gates from C-Clifford gates}
\label{app:many-yield}

Suppose an adaptive protocol implements $m_T$ output $T$ gates, each with per-gate error at most $\eta$. Run the protocol on $\ket{+}^{\otimes m_T}$ and denote its output by $\rho$.

Let $\mathcal U_C$ be the channel of $U_C$, and let $\mathcal D_c$ denote complete dephasing of the control in the computational basis. The dephased gate is
\begin{equation}
\mathcal D_c\circ\mathcal U_C
=
\frac12\mathcal U_C
+
\frac12\mathcal Z_c\circ\mathcal U_C,
\end{equation}
where $\mathcal Z_c$ denotes conjugation by $Z_c$. This is a stabilizer channel: it measures the control in the computational basis, retains the outcome in the control register, and applies $C$ to the target only on outcome $1$.

Let $\sigma$ be the output obtained by replacing each call to $\mathcal U_C$ with $\mathcal D_c\circ\mathcal U_C$. Write $\rho=\sum_z p_z\rho_z$, where $p_z$ and $\rho_z$ are the probability and conditional output of terminal record $z$, and $N_z$ is the number of calls on that record. In the mixture above, choosing the unchanged channel $\mathcal U_C$ at all $N_z$ calls reproduces the original record and contributes $2^{-N_z}p_z\rho_z$ to $\sigma$. All other histories contribute positive operators, giving
\begin{equation}
\sigma\geq\sum_z 2^{-N_z}p_z\rho_z .
\label{eq:many-free-comparison}
\end{equation}
The state $\sigma$ is a stabilizer mixture, possibly subnormalized if some paths do not terminate. Under a worst-case budget of $m$ calls, $N_z\leq m$ on every branch, so $\sigma\geq2^{-m}\rho$. An expected budget does not give this branchwise bound, so we retain the factor $2^{-N_z}$ in Eq.~\eqref{eq:many-free-comparison}.

We now test each output qubit with the projector onto $\ket{T}=T\ket{+}$ and let $J$ count the tests that pass. On $\rho$, each test passes with probability at least $1-\eta$, so $\mathbb E J\geq(1-\eta)m_T$ by linearity of expectation.

To bound the pass count on a free output, set $f=\cos^2(\pi/8)$, the largest fidelity of a stabilizer state with $\ket{T}$. On any chosen set of $j$ qubits of $\sigma$, the probability that all $j$ pass is at most $f^j$: the marginal is a stabilizer mixture, and the stabilizer fidelity of a product of single-qubit pure states is multiplicative~\cite{BravyiEtAl2019}. For $u>0$, expand $(1+u)^J=\prod_{i=1}^{m_T}(1+uJ_i)$, where $J_i$ indicates a pass. Each degree-$j$ term tests one specified subset, so the binomial theorem gives $\mathbb E_\sigma(1+u)^J\leq(1+fu)^{m_T}$.

Now let $N$ be the call count on the original protocol. A worst-input expected budget of $m$ gives $\mathbb E N\leq m$ on our probe, as does a worst-case budget of $m$. Applying Eq.~\eqref{eq:many-free-comparison} to the test outcomes and using Jensen's inequality for the exponential gives
\begin{equation}
\begin{aligned}
(1+fu)^{m_T}
&\geq \mathbb E_\sigma(1+u)^J
\geq \mathbb E\!\left[2^{-N}(1+u)^J\right] \\
&\geq 2^{-\mathbb E N}(1+u)^{\mathbb E J}
\geq 2^{-m}(1+u)^{(1-\eta)m_T}.
\end{aligned}
\label{eq:many-pass-count}
\end{equation}
The unmarked expectations include both the original protocol records and the test outcomes; no independence is used. If $1-\eta>f$, then $(1+u)^{1-\eta}>1+fu$ for all sufficiently small positive $u$, because the two sides agree at zero and the left side has the larger derivative. Fixing one such $u$ and taking logarithms gives $m_T\leq m/\log_2[(1+u)^{1-\eta}/(1+fu)]=\mathcal O(m)$, with a constant depending only on $\eta$.

The same argument also bounds the average yield if the protocol announces a variable number $M_T$ of outputs, each meeting the stated accuracy conditional on $M_T$. To see this, normalize the test statistic by $(1+fu)^{M_T}$. Its expectation on the free output is at most one, since the subset bound holds for every announced length. Applying the same Jensen step with $\mathbb E J\geq(1-\eta)\mathbb E M_T$ gives the same bound with $m_T$ replaced by $\mathbb E M_T$ (one may first retain at most $L$ outputs and then let $L$ increase).

The reverse direction needs its own accuracy threshold. The free channel that applies $I$ or the phase gate $S$ with equal probability is exactly $T$ followed by a Pauli $Z$ error of probability $\sin^2(\pi/8)$. Its normalized diamond distance from the ideal $T$ channel is therefore $\sin^2(\pi/8)$. At or above this error, arbitrarily many approximate $T$ gates can be produced without any C-Clifford calls.

\section{C-Clifford gates in quantum codes}
\label{app:distance-displacement}

We prove Theorem~\ref{thm:distance-displacement} by following a logical Pauli that $C$ changes and count, in two ways, the physical qubits on which it changes.
The code distance gives a lower bound: changing one logical Pauli into another must affect at least $d$ qubits.
For the upper bound, we show that the same change can be built from at most $\delta(C)$ changes of single-qubit Paulis, each affecting at most $b(C)$ qubits.

For any physical Pauli $P$, write 
\begin{equation}
D_C(P):=CPC^\dagger P^\dagger
\end{equation}
for the difference between $P$ and its image under $C$, ignoring overall Pauli phases.
Since $C$ induces a non-Pauli logical Clifford, it maps some logical Pauli to a different logical Pauli, even after ignoring phases.
Let $L$ be a physical representative of that logical Pauli.
Then $CLC^\dagger$ and $L$ differ by a nontrivial logical Pauli, represented by $D_C(L)$.
By the definition of code distance, every physical representative of a nontrivial logical Pauli has weight at least $d$, so
\begin{equation}
\operatorname{wt}\bigl(D_C(L)\bigr)\geq d.
\label{eq:logical-change-distance}
\end{equation}

To bound the same weight from above, consider the changes $D_C(X_1),D_C(Z_1),\ldots,D_C(X_n),D_C(Z_n)$ of the single-qubit Pauli generators.
Each has weight at most $b(C)$ by definition.
The key observation is that the change of a product of Paulis is the product of their individual changes, up to an overall phase.
Indeed, let $P$ and $Q$ be any two physical Pauli operators.
Using $D_C(P)=CPC^\dagger P^\dagger$ and $(PQ)^\dagger=Q^\dagger P^\dagger$, we obtain
\begin{equation}
\begin{aligned}
D_C(PQ)
&=(CPC^\dagger)(CQC^\dagger)Q^\dagger P^\dagger \\
&\doteq (CPC^\dagger)P^\dagger(CQC^\dagger)Q^\dagger
=D_C(P)D_C(Q),
\end{aligned}
\label{eq:app-pauli-change-product}
\end{equation}
where $\doteq$ denotes equality up to an overall phase.
In the second line, we move $P^\dagger$ to the left past $Q^\dagger$ and $CQC^\dagger$.
Both are Paulis because $C$ is Clifford, so each interchange can introduce only a sign and does not affect the support.

Since every physical Pauli is a product of the single-qubit generators up to phase, repeated application of Eq.~\eqref{eq:app-pauli-change-product} expresses $D_C(L)$ as a product of their changes.
If $L$ has large weight, this expression may contain many factors.
However, different generators can produce the same change, or a change that is itself a product of others.
It therefore suffices to count how many of these changes are independent.

To see how many are independent, note that two Paulis $P$ and $Q$ give the same change precisely when $P^\dagger Q$ is fixed by $C$ up to phase.
Hence each distinct change arises from exactly $|\Fix(C)|$ of the $4^n$ phase-free Paulis.
There are therefore $4^n/|\Fix(C)|=2^{\delta(C)}$ distinct changes in total.
Since the single-qubit changes generate all of them, we can select $\delta(C)$ independent changes directly from that list.
This last point matters: each selected change still has weight at most $b(C)$ because it comes from a single-qubit Pauli.

Now $D_C(L)$ is a product of a subset of these $\delta(C)$ changes; no factor is needed twice, since a repeated Pauli cancels up to phase.
The product acts only on the union of the supports of its factors.
Combining this upper bound with Eq.~\eqref{eq:logical-change-distance} gives
\begin{equation}
d
\leq \operatorname{wt}\bigl(D_C(L)\bigr)
\leq b(C)\,\delta(C).
\label{eq:app-distance-displacement}
\end{equation}
In particular, if $C$ is a tensor product of disjoint Clifford blocks of at most $n_{\rm blk}$ qubits each, the change of a single-qubit Pauli is confined to its own block.
Thus $b(C)\leq n_{\rm blk}$ and $\delta(C)\geq\lceil d/n_{\rm blk}\rceil$.

\section{Control measurement replacement}
\label{app:terminal-replacement}

We prove Theorem~\ref{thm:terminal-replacement} by replacing the control measurement with a direct measurement of an eigenvalue of $C$, followed by classical sampling.
Let $C$ be an $n$-qubit Clifford satisfying $C^2=e^{i\theta}P$ for a Pauli $P$.
Writing its spectral decomposition as $C=\sum_\lambda\lambda\Pi_\lambda$, the reduced control state after applying $U_C$ to $\ketbra{+}{+}\otimes\rho$ is
\begin{equation}
\sigma_c
=
\sum_\lambda p_\lambda\ketbra{+_\lambda}{+_\lambda},
\qquad
\ket{+_\lambda}
:=
\frac{\ket{0}+\lambda\ket{1}}{\sqrt2},
\label{eq:control-spectral-mixture}
\end{equation}
where $p_\lambda=\operatorname{Tr}(\Pi_\lambda\rho)$.
Thus, after sampling $\lambda$ from a spectral measurement of $C$, we can reproduce any requested control measurement $\{E_b\}$ by classically sampling $b$ with probability $p(b|\lambda)=\bra{+_\lambda}E_b\ket{+_\lambda}$.
Indeed,
\begin{equation}
p(b)
=
\sum_\lambda p_\lambda p(b|\lambda)
=
\operatorname{Tr}(E_b\sigma_c).
\label{eq:recovered-control-distribution}
\end{equation}
It remains to show that the spectral measurement requires at most one $T$ gate.

The Pauli-square-root Clifford canonical form~\cite{SurtiDaguerreKim2026} expresses $C$, up to phase, as a Pauli times commuting $\pi/4$ Pauli rotations.
A Clifford change of basis $W$ maps their rotation axes to $Z$-type Paulis, yielding
\begin{equation}
WCW^\dagger
=
\alpha X^{\mathbf a}D,
\qquad
X^{\mathbf a}:=\bigotimes_{j=1}^{n}X_j^{a_j},
\label{eq:psc-monomial-form}
\end{equation}
where $\mathbf a=(a_1,\ldots,a_n)$ is a binary vector, $D$ is a diagonal Clifford and $\alpha$ retains the overall phase.
If $\mathbf a=0$, computational-basis measurements directly determine an eigenvalue using stabilizer operations alone.
If $\mathbf a\neq0$, a CNOT and SWAP network maps $X^{\mathbf a}$ to $X_1$ while preserving diagonality, giving $\widehat C=\alpha X_1D'$.
Measuring the remaining qubits in the computational basis commutes with $\widehat C$ and reduces its spectral measurement to a single-qubit problem.

For an outcome $y\in\{0,1\}^{n-1}$, write $D'\ket{s,y}=d_s(y)\ket{s,y}$.
The remaining block is
\begin{equation}
\widehat C_y
=
\alpha
\begin{pmatrix}
0 & d_1(y)\\
d_0(y) & 0
\end{pmatrix}
=
\gamma_y XS^{j_y},
\label{eq:single-qubit-psc-block}
\end{equation}
where $\gamma_y=\alpha d_0(y)$ and $j_y\in\{0,1,2,3\}$.
The latter follows because a diagonal Clifford is generated, up to phase, by $S$ and $\operatorname{CZ}$ gates, so $d_1(y)/d_0(y)=i^{j_y}$.
For even $j_y$, the block has a Pauli eigenbasis; for odd $j_y$, its eigenbasis is rotated by $\pi/4$ from an equatorial Pauli basis.
Its measurement therefore requires at most one $T$ or $T^\dagger$ gate, which have the same $T$-count since $T^\dagger=S^\dagger T$.
The complete measurement record determines an eigenvalue $\lambda$ of $C$.
Because the measurements refine the spectral projectors of $C$, they produce precisely the probabilities $p_\lambda$ required in Eq.~\eqref{eq:control-spectral-mixture}.

Each run consumes one copy of $\rho$ and reproduces the original control-outcome distribution without postselection or reweighting.
The same estimator therefore retains its variance and requires the same number of samples to achieve a given accuracy, so there is no sampling overhead.
This proves Theorem~\ref{thm:terminal-replacement}.

\end{document}